\documentclass[12pt]{spieman}  
\usepackage{amsmath,amsfonts,amssymb}
\usepackage{graphicx}
\usepackage{setspace}
\usepackage{tocloft}
\usepackage{comment}
\usepackage{placeins}

\title{Prototyping Results of the Relay-Optics-Free Shack–Hartmann Wavefront Sensor for the GMT Laser Tomographic Adaptive Optics}

\author[a,*]{Hajime Ogane}
\author[a]{Brian W. Taylor}
\author[a]{Gaston Gausachs}
\author[b]{Israel Vaughn} 
\author[a]{Alexey Grigoriev}
\author[a]{Kyle Butler}
\author[a]{Tony Travouillon} 
\author[a]{Rob Sharp} 
\author[c]{Richard Demers} 
\author[c]{Juan Pablo Haddad} 
\author[c]{Bo Xin} 
\affil[a]{Advanced Instrumentation and Technology Centre, Research School of Astronomy and Astrophysics, Australian National University, Canberra, ACT 2611, Australia}
\affil[b]{School of Engineering and Technology, UNSW Canberra, Canberra, ACT 2600, Australia}
\affil[c]{GMTO Corporation, 465 N. Halstead St., Suite 250, Pasadena, CA 91107 USA}

\cftpagenumbersoff{figure}
\cftpagenumbersoff{table} 
\begin{document} 
\singlespacing 
\maketitle

\begin{abstract}

The Giant Magellan Telescope Laser Tomographic Adaptive Optics (GMT-LTAO) system requires six Shack-Hartmann sensors for its wavefront sensing system called the Laser Tomography Wavefront Sensor (LTWS). To minimize the system size and complexity, we have prototyped a ``relay-optics-free" configuration, where a custom-designed microlens array (MLA) is positioned directly in front of the CMOS detector. By removing the detector's protective window and utilizing a very short back-focal length (0.105 mm), this design eliminates the need for conventional relay optics, thereby reducing optical losses and mechanical volume. In this paper, we present the design and prototyping results of this configuration. We successfully implemented a specialized mechanical interface for the C-BLUE 2 camera to achieve high-precision alignment and conducted a dry-nitrogen purging procedure to enable stable operation at low temperatures without condensation. Our experimental results demonstrate that the spot grid alignment is determined solely by the MLA's manufacturing precision. A spatial gradient in the spot size and subaperture pixel scale was observed, indicating a slight tilt between the MLA and the detector plane, which needs to be reduced to fully satisfy the requirements. Nevertheless, the required spot separation and field of view were achieved, and these results validate the feasibility of the relay-optics-free architecture as a robust and compact solution for next-generation adaptive optics systems.

\end{abstract}


{\noindent \footnotesize\textbf{*}Contact author email,  \linkable{hajime.ogane@anu.edu.au} }

\begin{spacing}{1}   

\section{Introduction}
\label{sect:intro}  

In recent years, next-generation large ground-based telescopes such as the Giant Magellan Telescope (GMT \cite{johns2006giant}), the Extremely Large Telescope (ELT \cite{gilmozzi2007european}),  and the Thirty Meter Telescope (TMT \cite{nelson2008status}) have moved into advanced stages of development. 
These telescopes are expected to achieve unprecedented angular resolution and sensitivity, enabling significant advances in areas such as the direct imaging of exoplanets and observations of the early universe.
However, ground-based observations suffer from severe image degradation caused by wavefront distortions induced by atmospheric turbulence. 
To overcome this limitation, adaptive optics (AO) systems are employed to measure and correct the distorted wavefront in real time, thereby enabling imaging performance close to the diffraction limit of the telescope.

One of the primary AO modes for the GMT is GMT Laser Tomography Adaptive Optics (GMT-LTAO \cite{conan2012giant}), which utilizes six laser guide stars (LGS) arranged around the science field and one off-axis natural guide star (NGS) as reference sources. In the GMT-LTAO system, high-order wavefront aberrations are tomographically estimated from the six LGS wavefronts measured by the Laser Tomography Wavefront Sensor (LTWS \cite{demers2024adaptive}), which consists of six Shack-Hartmann wavefront sensors (SH-WFS). 
An SH-WFS optically divides the telescope aperture with a microlens array (MLA) placed at a pupil conjugate position, and calculates local wavefront gradients from the displacements of the focal spots formed by the subapertures. 
Owing to its simple structure and high reliability, the SH-WFS is one of the most widely used wavefront sensors, and is employed at observatories such as the W. M. Keck Observatory, the Gemini Observatory, the Gran Telescopio Canarias, and the Very Large Telescope, as well as in all upcoming large observatories equipped with AO. 
Each SH-WFS in the LTWS divides the $25.4\ \text{m}$ diameter telescope aperture into $60 \times 60$ subapertures, similar to the configurations adopted as the standard for high-order wavefront sensors of the ELT and TMT \cite{harmoni2022, NFIRAOS2018}.

As a detector for the SH-WFS in high-order wavefront sensing, the C-BLUE 2 camera from First Light Imaging \texttrademark\ (Meyreuil, France, FLI) has been considered a promising candidate in the AO community \cite{gach2022c}, and its image sensor has been evaluated for the LGS wavefront sensors of ELT HARMONI and TMT NFIRAOS \cite{Zibo2022}. 
The camera is equipped with the IMX425LLJ global-shutter CMOS image sensor from Sony \texttrademark\ (Tokyo, Japan).
Its key features include a large format of $1608 \times 1104$ pixels with a $9\ \mu\mathrm{m}$ pixel size, while maintaining a low readout noise of less than $3\ \mathrm{e^{-}/pixel}$. 
Furthermore, it achieves a frame rate of 481 frames/s for the full frame at 12-bit quantization, and even higher frame rates with region-of-interest readout. 
As in other global-shutter CMOS sensors, each pixel requires a light-shielded memory area for signal storage, which reduces the photosensitive area of the pixel. 
To compensate, the IMX425LLJ incorporates small on-chip microlenses that focus the incident light onto the photosensitive area of each pixel. 
As a result, the sensitivity decreases as the incidence angle of the chief ray increases \cite{Zibo2022}. 

Direct-imaging SH-WFSs, in which the MLA is placed directly in front of the detector, are commercially available, for example from Thorlabs and Imagine Optic, and have also been used for smaller fields of view (FoV) \cite{AOF}. However, they are not designed to provide the wide FoV needed to accommodate the elongated LGS while keeping the incidence angles within the acceptance angle of the detector. The LGS wavefront sensors of ELT-class instruments therefore resort to space-hungry relay optics that re-image the MLA spots onto the detector. 
The ELT HARMONI \cite{harmoni2022} employs high-performance relay optics with six lenses, achieving a spot grid distortion below $\pm0.03$ subaperture and a telecentric error below $\pm1.5^\circ$. TMT NFIRAOS \cite{NFIRAOS2018} adopts a similar six-lens relay design. Both also adopt a double-sided lenslet array \cite{Zibo2022}, which keeps the chief rays of the spots across the field perpendicular to the image plane. 
As a whole, the combination of a double-sided MLA and spot relay optics has become the standard for high-order wavefront sensors of ELT-class instruments. 
Meta-optics have also been proposed to mitigate the LGS elongation itself, such as a metasurface-based toroidal lenslet array that compresses the elongated spots and optimizes detector sampling \cite{munro2024metasurface}, but they have yet to be implemented in an observatory instrument.

Such multi-element relay optics, however, increase the optical complexity and the system size, which is a critical issue for the GMT instruments. 
The multiple optical elements also make it harder to achieve the required alignment precision and to maintain the mechanical stability against gravitational deformation and temperature fluctuations. 
In the GMT architecture, the LTWS is designed to be mounted directly onto each science instrument, necessitating the manufacture and maintenance of multiple LTWS units corresponding to the number of AO-equipped instruments. 
Under these conditions, any increase in the cost, volume, and weight of each SH-WFS unit can become a significant challenge for the overall instrument design. More critically, the volume available to the LTAO wavefront sensors does not allow for the long optical relays that have been the obvious solution for the ELT and TMT.
Consequently, eliminating the relay optics almost entirely to realize an optically and mechanically simple configuration is required in the GMT context.

In this study, we explore the design and prototyping of a ``relay-optics-free'' SH-WFS configuration for the GMT-LTAO system, in which a double-sided lenslet array designed to keep the incidence angles within the acceptance angle of the detector over the wide LGS FoV is positioned directly in front of the detector, eliminating the conventional relay optics. 
Based on the design modifications made to the LTWS during the GMT-LTAO delta preliminary design review conducted in 2024, this paper first describes the optical and mechanical characteristics of the proposed configuration, and then presents the results of experimental validation performed during the prototyping phase in 2025.


\section{GMT-LTAO Laser Tomography Wavefront Sensor}

The GMT-LTAO uses an asterism of six sodium LGS, arranged on a circle of 30 arcsec radius to surround the science field. 
The six LGS are created by the Laser Guide Star Subsystem (LGSS \cite{rey2024laser}), which includes six identical laser launching telescopes in a side-launch configuration. 
Using the six LGS, high-order wavefront aberrations within the field are tomographically estimated by the corresponding six SH-WFS in the LTWS. 
The LGS wavefront measurements are insensitive to tip and tilt because the laser beam propagates through the turbulence on both the upward and downward paths, and the measured focus is affected by variations in the sodium layer altitude. In addition, the SH-WFS is inherently blind to segment piston errors. Therefore, the low-order wavefront aberrations including focus, tip, tilt and segment piston are measured from the NGS wavefront acquired by the On-Instrument Wavefront Sensor (OIWFS) in the science instrument. 
The total wavefront errors are corrected in real time by the Adaptive Secondary Mirror Subsystem (ASMS \cite{groark2024gmt}), enabling diffraction-limited imaging for wavelengths longer than 960 nm within a FoV limited by the isoplanatic angle.
This correction workflow is calibrated and tested during commissioning phase using the AO test camera (AOTC \cite{demers2024adaptive}) before moving to the final telescope configuration, where the corrected light is directed to science instruments, such as the GMT Integral Field Spectrograph (GMTIFS \cite{Sharp2016}) and the GMT Near-Infrared Spectrograph (GMTNIRS \cite{Jaffe2006}).

\begin{figure}
  \centering
  \includegraphics[width=\linewidth]{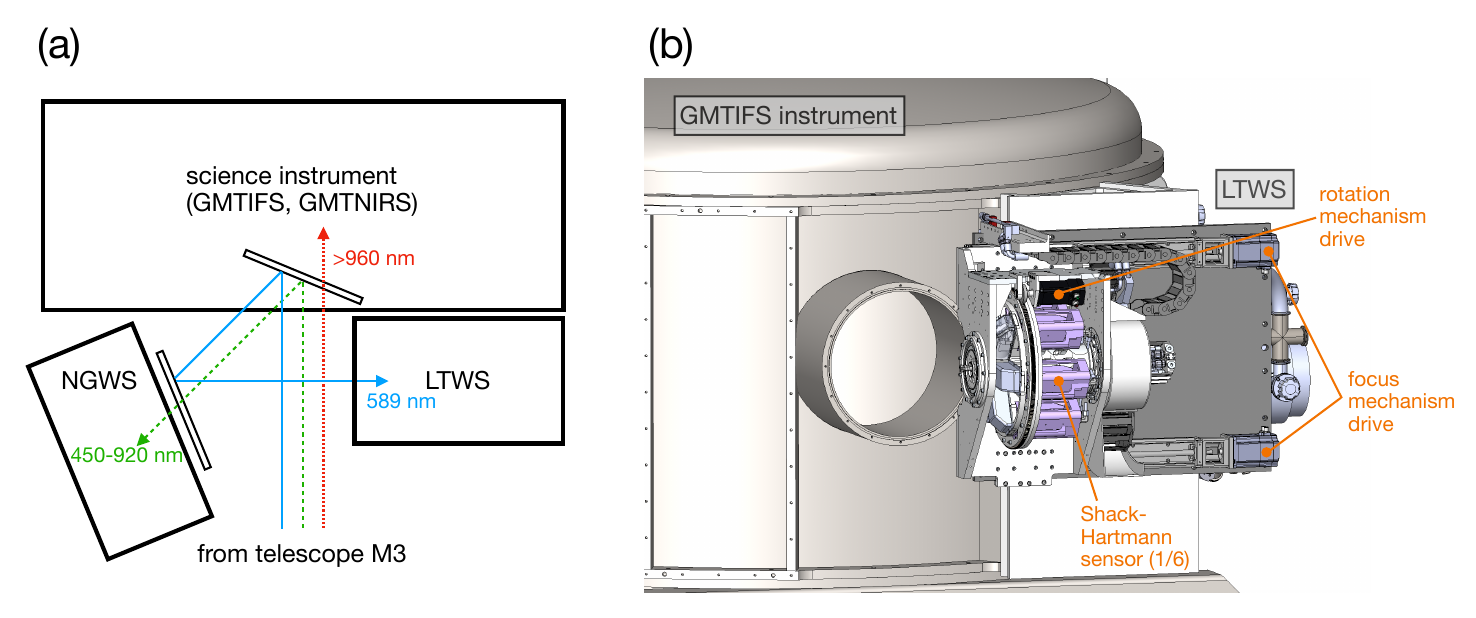}
  \caption{(a) Conceptual layout of the LTWS. The LTWS and NGWS are mounted directly onto the front surface of the science instrument. The 589 nm LGS light is directed into the LTWS via the two dichroic mirrors attached to the science instrument and NGWS. (b) CAD model of the current LTWS design with GMTIFS envelope (NGWS is not shown in this panel). Six SH-WFS can be adjusted relative to the optical axis through the rotation and focus mechanisms.}
  \label{fig:ltwsOverview}
\end{figure}

The LTWS is directly mounted to the front of the science instruments that utilize the LTAO observation mode, as shown in \autoref{fig:ltwsOverview}. 
Light from the science field, including that from the guide stars, is directed to the science instrument through the telescope. 
The entrance window of the science instrument has a dichroic coating, which allows light with wavelengths longer than 960 nm to pass into the instrument while reflecting shorter wavelengths toward the Natural Guide Star Wavefront Sensor (NGWS \cite{pinna2014design}), which measures high-order wavefront in NGS AO mode. The entrance window of the NGWS features an additional dichroic coating, and light with wavelengths between 588.0 nm and 590.6 nm are reflected toward the LTWS, while other wavelengths enters the NGWS.
Incident light from the LGS on the LTWS is reflected in six different directions by pick-off mirrors located after the telescope focal plane. 
Each of the reflected beams is then directed through a collimator optical system to the SH-WFS positioned at the telescope pupil plane. 

The LTWS has three main characteristics that dominate the design of its optical and mechanical assembly. 
These are: 1) The LGS asterism consists of 6 LGS equally spaced on a circle of 30 arcsec radius centered on the telescope’s optical axis. The LTWS assembly therefore consists of 6 LGS WFS with at least the first optical elements equally spaced on a circle of approximately 30 arcsec radius centered on the telescope’s optical axis, 2) The LGS asterism is fixed with respect to the telescope, whereas the science field rotates with respect to the telescope due to the alt-azimuth mount. The science instruments, on which the LTWS is mounted, are located on the Gregorian Instrument Rotator (GIR) and rotate to track this field rotation. The LTWS assembly must therefore rotate relative to the instrument in the opposite direction to keep the WFS aligned with the LGS asterism, and 3) The distance to the LGS varies with telescope elevation and with mean altitude of the sodium layer. 
The LGS image must refocus to remain conjugated to the sodium layer under telescope elevation angle changes and sodium layer altitude changes.

In this paper, one of the six SH-WFS in the LTWS, which consists of a MLA and a detector, is the object of prototyping. The main requirements imposed on the SH-WFS part of the LTWS are summarized in \autoref{tab:requirements}.

\begin{table*}
\caption{Relevant requirements of the SH-WFS subsystem.} 
\label{tab:requirements}
\begin{center}       
\begin{tabular}{|l|p{9cm}|}
\hline
\rule[-1ex]{0pt}{3.5ex}  Parameter & Requirement  \\
\hline\hline
\rule[-1ex]{0pt}{3.5ex}  WFS Type and Size (P1) & The LTWS wavefront sensors shall be of a Shack-Hartmann type with 60.0 +0.00 / -0.05 subapertures across the diameter of the GMT pupil. \\
\hline
\rule[-1ex]{0pt}{3.5ex}  Field of View (P2) & The LTWS wavefront sensor Shack-Hartmann subapertures shall have a field of view of $\geq$ $9.2 \times 9.2$ arcsec (goal: $12.0 \times 12.0$ arcsec). \\
\hline
\rule[-1ex]{0pt}{3.5ex}  Pixel Scale (P3) & The LTWS wavefront sensors shall have a mean plate scale, at the lenslet array focal plane, between 0.70 and 0.86 arcsec/pixel. \\
\hline
\hline
\rule[-1ex]{0pt}{3.5ex}  Lenslet Array Position (P4) & The LTWS shall maintain the lenslet array of each WFS centered on the detector with a deviation of $\leq$ 25\% of a pixel. \\
\hline
\rule[-1ex]{0pt}{3.5ex}  Image Quality (P5) & The LTWS shall maintain a PSF width on the Shack-Hartmann spots of better than $0.4$ arcsec FWHM. \\
\hline
\hline
\rule[-1ex]{0pt}{3.5ex}  Detector Number of Pixels (P6) & Each LTWS detector shall have at least $720 \times 720$ pixels ($840 \times 840$ goal). \\
\hline
\rule[-1ex]{0pt}{3.5ex}  Detector Maximum Frame Rate (P7) & The LTWS detectors shall have a maximum frame rate $\geq$ 500 frames/s (goal 1000 frames/s) when reading the number of pixels required by the selected optical design. \\
\hline
\rule[-1ex]{0pt}{3.5ex}  Detector Read Noise (P8) & The LTWS detectors shall have an average read noise of $\leq$ 3.0 electrons/pixel when reading the number of pixels required by the optical design at 500 frames/s. \\
\hline
\rule[-1ex]{0pt}{3.5ex}  Detector Inoperable Pixels (P9) & The LTWS detectors shall have less than 0.1\% inoperable pixels. \\
\hline 
\rule[-1ex]{0pt}{3.5ex}  Detector Inoperable Pixel Clusters (P10) & The LTWS detectors shall have $\leq$ 15\% of all inoperable pixels in clusters. \\
\hline 
\hline 
\end{tabular}
\end{center}
\end{table*}


\section{Relay-optics-free wavefront sensor design}
\label{sec:design}

To design a compact wavefront sensor system with minimal optical loss that meets the requirements for GMT-LTAO, we conducted a comprehensive study encompassing detector selection, optical design of the MLA, and mechanical integration of the entire SH-WFS.

\subsection{Detector Selection}
\label{sec:detector}

A market study was conducted to select the optimal detector. The performance requirements for the standalone detector are primarily defined by the number of pixels, frame rate, readout noise, and cosmetics as shown in \autoref{tab:requirements}. In addition to these criteria, we required a sufficiently large pixel size to mitigate MLA manufacturing difficulties, and a global shutter readout to prevent image distortion during high speed imaging. Consequently, the C-BLUE 2 1.7MP from FLI \cite{gach2022c}, which incorporates the IMX425LLJ CMOS sensor from Sony, was selected as the new baseline after the Preliminary Design Review (PDR). The basic parameters of the IMX425LLJ are listed in \autoref{tab:detectorSpec}, together with the corresponding requirements in \autoref{tab:requirements}, demonstrating its suitability. Although the full-frame rate listed in \autoref{tab:detectorSpec} is below 500 frames/s, the frame rate requirement in \autoref{tab:requirements} applies to the number of pixels required by the optical design, which is $840 \times 840$ pixels for the $60 \times 60$ subapertures. By reading out only 848 rows covering this region with a small margin, the C-BLUE 2 achieves frame rates of 604 frames/s with 12-bit quantization and 705 frames/s with 10-bit quantization, both of which satisfy the requirement. Furthermore, the C-BLUE 2 is the only detector utilizing the IMX425LLJ that offers cooling capabilities as a standard option, providing a significant advantage for thermal management.

\begin{table}
\caption{Basic parameters of Sony IMX425LLJ sensor.} 
\label{tab:detectorSpec}
\begin{center}       
\begin{tabular}{lp{7.5cm}p{2.5cm}}
\hline
Parameter & Specification & Requirement \\
\hline
\hline
\rule[-1ex]{0pt}{3.5ex}  Sensor type & science CMOS & -- \\
\rule[-1ex]{0pt}{3.5ex}  Shutter type & global shutter & -- \\
\rule[-1ex]{0pt}{3.5ex}  Number of pixels & $1608 \times 1104$ & $\geq 720 \times 720$\\
\rule[-1ex]{0pt}{3.5ex}  Pixel size & 9 $\mathrm{\mu m}$ & -- \\
\rule[-1ex]{0pt}{3.5ex}  Number of bits & 8, 10, 12 bits & -- \\
\rule[-1ex]{0pt}{3.5ex}  Framerate & 481$^{*}$ fps (full frame, 12 bits) & $\geq$ 500 fps \\
\rule[-1ex]{0pt}{3.5ex}  Readout noise & 2.33 $e^{-}$ (12 bits, high gain, 24dB, 50$\mathrm{\mu s}$ exp.) & $\leq$ 3.0 $e^{-}$ \\
\rule[-1ex]{0pt}{3.5ex}  Dark current & 0.96 $e^{-}$\,sec$^{-1}$ (high gain, 24dB) & -- \\
\rule[-1ex]{0pt}{3.5ex}  Quantum efficiency & 70 \% (589 nm) & -- \\
\hline
\end{tabular}\\[1ex]
{\footnotesize $^{*}$The requirement is satisfied by the region-of-interest readout as described in the text.}
\end{center}
\end{table} 

Another decisive factor in this selection was that the IMX425LLJ has been extensively evaluated for use in LGS wavefront sensors for ELT HARMONI and TMT NFIRAOS by Ke et al. \cite{Zibo2022}. According to the study, a critical characteristic of the IMX425LLJ is its ``angle of acceptance". The sensor features an on-chip microlens on each pixel to enhance photon collection efficiency. While this improves on-axis sensitivity, the sensitivity decreases at larger angles of incidence as the focal spot shifts away from the center of the photosensitive area. This angular dependence is an intrinsic feature of the sensor caused by its on-chip microlenses, and it occurs regardless of whether an external MLA is placed in front of the detector. In a SH-WFS, however, the angles of incidence at the sensor plane are determined by the MLA optical design, which therefore needs to keep them within the acceptance angle of the sensor. Experimental characterization by Ke et al. \cite{Zibo2022} showed that sensitivity drops sharply when the angle of incidence at the sensor plane exceeds 10 degrees. Specifically, at 10 degrees, the minimum sensitivity falls to approximately 80\% of the peak value with normal incidence, and further decreases to about 70\% at 11 degrees.

\subsection{Microlens Array Design}
\begin{table*}
\caption{MLA optical requirements}
\label{tab:mlaRequirements}
\begin{center}        
\begin{tabular}{|p{4.0cm}|p{7.5cm}|p{4.0cm}|}
\hline
\rule[-1ex]{0pt}{3.5ex} Parameter & Requirement & Derivation\\
\hline\hline
\rule[-1ex]{0pt}{3.5ex} MLA specification & Each MLA shall consist of $60 \times 60$ square lenslets with the part 60.0 +0.00 / -0.05 subapertures across the diameter of the GMT pupil. (corresponds to $6.3\ \mu\text{m}$ size error across the array) & P1\\
\hline
\rule[-1ex]{0pt}{3.5ex} Subaperture size & Each lenslet within the lenslet array shall have a square subaperture with mean dimensions equal to 108 \textmu m $\times$ 108 \textmu m (126 \textmu m $\times$ 126 \textmu m goal) for 9 \textmu m square pixels. & P3, P6 and pixel size\\
\hline
\rule[-1ex]{0pt}{3.5ex} FoV & Each lenslet shall have a square FoV with dimensions of $8.6^\circ$ ($11.22^\circ$ goal) $\pm0.1^\circ$ & P2 and primary to relay pupil angular magnification\\
\hline
\rule[-1ex]{0pt}{3.5ex} Image quality & FWHM of MLA PSF will be $\le 4.5$ \textmu m & P5\\
\hline
\rule[-1ex]{0pt}{3.5ex} Design wavelength & The MLA will be designed for $589$ nm light & LGS wavelength\\
\hline
\rule[-1ex]{0pt}{3.5ex} Design focal length & Each MLA lenslet shall have an EFL of $0.838$ mm ($0.641$ mm goal) & Half FoV, number of pixels per subaperture, and the pixel size\\
\hline
\rule[-1ex]{0pt}{3.5ex} Output angle & Each MLA lenslet shall have a maximum ray angle of no greater than $10^\circ$ & Experimental acceptance angle data for IMX425LLJ by Ke et al. \cite{Zibo2022}\\
\hline
\end{tabular}
\end{center}
\end{table*}
The optical design of the MLA was driven by the specific characteristics of the detector, including the angle of acceptance and the 9 $\mathrm{\mu m}$ pixel size of the IMX425LLJ sensor. To satisfy the LGS spot sampling requirements, each subaperture was designed to cover 14 pixels, resulting in a subaperture pitch of 0.126 mm. Given the division of the pupil into 60 subapertures across its diameter, the total pupil image diameter on the MLA is calculated to be 7.56 $\mathrm{mm}$. Since the telescope pupil diameter of 25.448 m is reduced to 7.56 mm on the MLA, field angles are magnified by a factor of about 3366. The target on-sky FoV of 12 arcsec therefore corresponds to an internal FoV of 11.22$^\circ$ at the MLA. Mapping this FoV onto the allocated 14 pixels requires an effective focal length of 0.641 mm. The MLA requirements are summarized in \autoref{tab:mlaRequirements}. 

\begin{figure}
  \centering
  \includegraphics[width=0.8\linewidth]{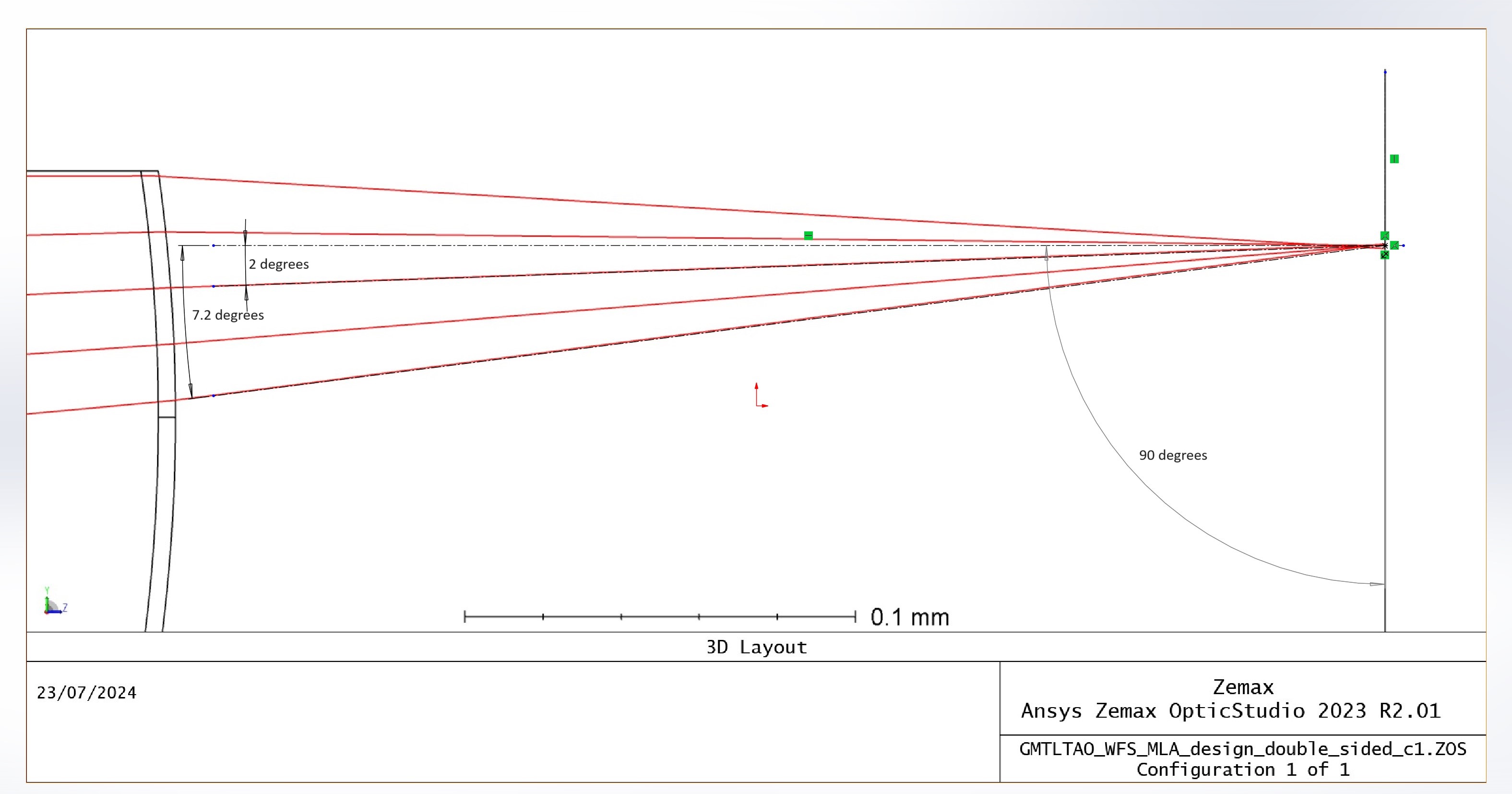}
  \caption{Center ray angle and maximum edge ray angle. Both rays are subject to the transmission effects found in the IMX425LLJ sensor.}
  \label{fig:mlaDesignAngIll}
\end{figure}

For incidence angles greater than 10 degrees at the sensor plane, there is a severe falloff in sensitivity at the photodiodes of the pixels \cite{Zibo2022}. The angle effects are illustrated in \autoref{fig:mlaDesignAngIll}. A center ray angle as close to zero as possible, $2^\circ$ in this example, and a ray bundle as slow as possible, with a maximum angle of $7.2^\circ$ in this example, are preferred.

\begin{figure}
  \centering
  \includegraphics[width=\linewidth]{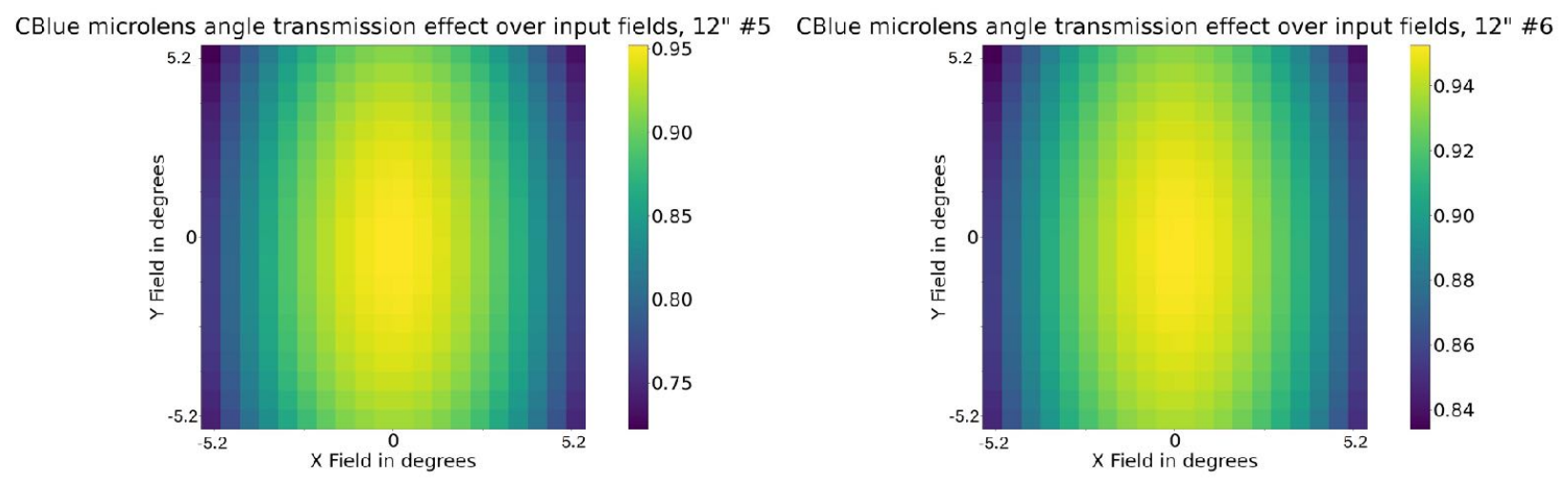}
  \caption{Model of transmission over field angle for an IMX425LLJ sensor given the angular transmission results of Ke et al. \cite{Zibo2022}. The single-sided design is shown on the left and the double-sided design on the right.}
  \label{fig:mlaDesignAng}
\end{figure}

In order to assess the impact of the IMX425LLJ sensor acceptance angle, a model was run for each design. The model uses a $20 \times 20$ grid of points over the square FoV for the specific design, with falloff data provided by Ke et al. \cite{Zibo2022}. For each grid point over the field, the angular transmission curve in Fig. 2 of Ke et al. \cite{Zibo2022} was used to compute a transmission effect for the IMX425LLJ sensor. A $20 \times 20$ grid of rays over the pupil of the respective MLA element, focused at the sensor plane, was propagated, and the x- and y-components of the angle were calculated for each ray. The transmission for each ray was then added together to get a total transmission for the field angle. Plots for the model are shown in \autoref{fig:mlaDesignAng}.
Both designs were optimized for the requirements in \autoref{tab:mlaRequirements}, with a merit function that included minimizing the ray angles for both the center ray and the ring of rays at the edge of the pupil for each field with respect to the sensor normal. There are clear transmission effects, especially at the edge of the fields due to the angular acceptance of the sensor. The maximum and minimum transmissions for each design are annotated in \autoref{tab:mlaDesignAng}. The single-sided transmission is as low as $70\%$ vs $83\%$ for the double-sided design.
\begin{table}
\caption{Transmission effects of the IMX425LLJ sensor in the C-BLUE 2 camera for single-sided and double-sided lenslet designs.} 
\label{tab:mlaDesignAng}
\begin{center}
\begin{tabular}{|c|c|c|c|}
\hline
Design & Max Transmission (\%) & Min Transmission (\%) & Difference (\%) \\
\hline
single-sided & 95 & 70 & 25 \\
\hline
double-sided & 95 & 83 & 12 \\
\hline
\end{tabular}
\end{center}
\end{table}

\begin{figure}
  \centering
  \includegraphics[width=0.8\linewidth]{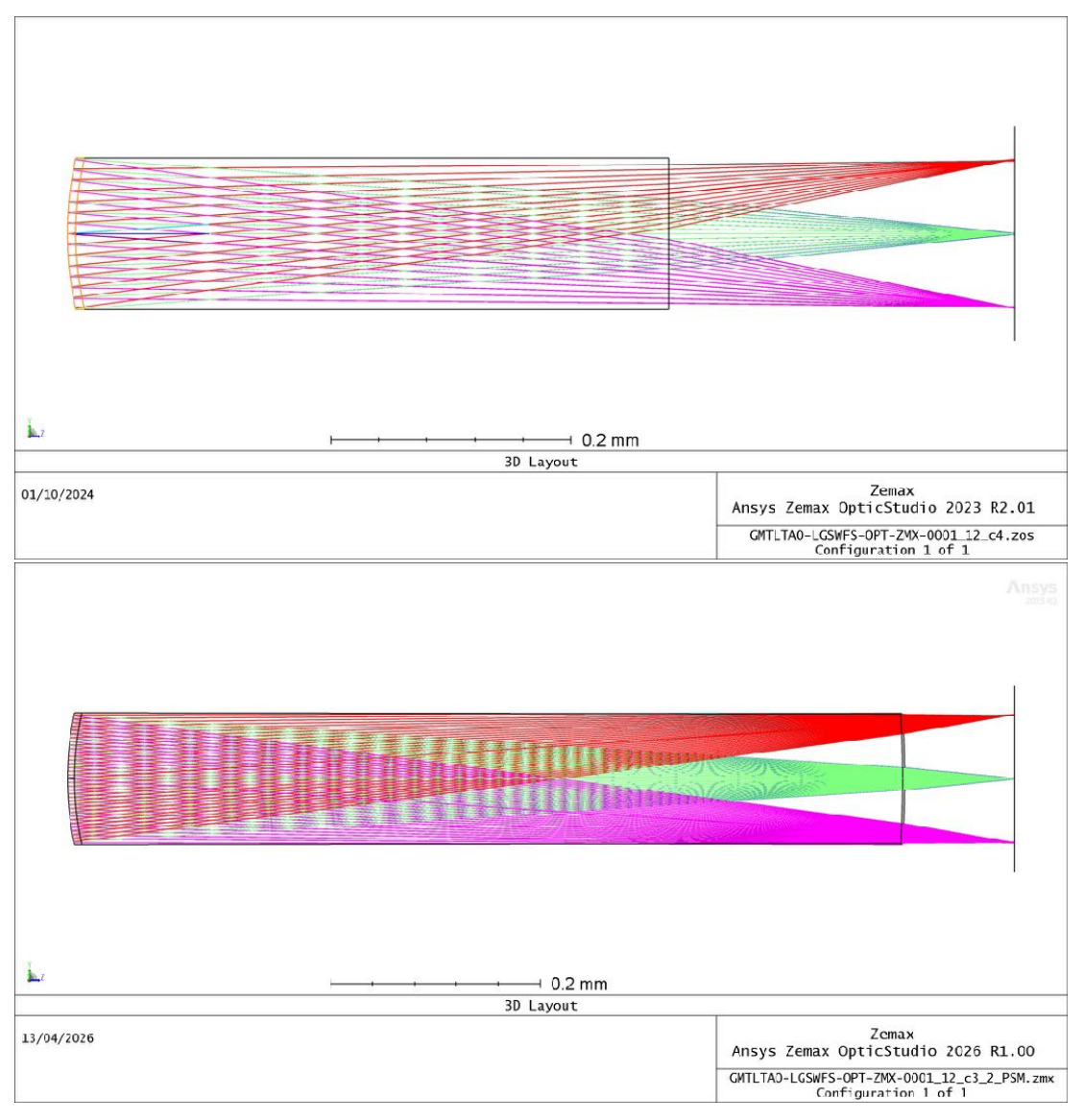}
  \caption{Optical layouts of a single lenslet of the designed MLA for a single-sided design (top) and a double-sided design (bottom). Lines with different colors represent rays from different field angles. The outermost rays correspond to the edges of the 12 arcsec on-sky FoV. The single-sided design uses a 0.5 mm substrate and the double-sided design uses 0.8 mm substrate.}
  \label{fig:mlaDesign}
\end{figure}

The manufacturing process for a fused silica MLA is typically lithography, alternatives such as polymer pressed on glass\cite{viavisolutions2022microlens} were considered but these other technologies are not proven for long ($>10$ year) lifetimes. Fused silica wafer substrates for lithographic processing come in standard thicknesses of 0.5, 0.7, 1.0, and 1.1 mm. The initial single surface design utilized a 0.5 mm substrate to increase the distance between the MLA and detector surface compared with other substrate thicknesses. The primary issue for the single surface design was that it did not adequately meet the acceptance angle requirement on the detector. The optimization for the double-sided design was unable to meet the requirements using a standard substrate thickness, so that parameter was allowed to vary. Reoptimization resulted in a thickness close to 0.8 mm. We then fixed the double-sided design thickness at 0.8 mm and reoptimized against the requirements to produce the final design. No single-sided design was able to meet the angle requirement. The optical layouts of the single-sided and double-sided designs are shown in \autoref{fig:mlaDesign}.

The optical power on the rear surface of the biconvex lenslet acts as a field lens that bends the chief rays toward the normal of the detector, so that the maximum angle of incidence is kept within the acceptance angle. The final MLA optical design parameters satisfying these conditions are summarized in \autoref{tab:mlaDesign}. The lithographic process generates an entire wafer of lenslets that must then be diced into smaller parts.  The clear aperture size was increased to $65 \times 65$ subapertures on the MLA parts to ensure no chipping at the edge of the clear aperture and to provide clearance for coating and coating chipping. Finally, additional mounting area and margin was added to achieve the final size of $\sim 12 \times 10$ mm, with additional area for bonding on 2 sides and surface contact on the shorter sides with the aluminum mount.

\begin{table}
\caption{Optical parameters of the designed MLA.} 
\label{tab:mlaDesign}
\begin{center}       
\begin{tabular}{ll} 
\hline
\rule[-1ex]{0pt}{3.5ex}  Parameter & Specification  \\
\hline\hline
\rule[-1ex]{0pt}{3.5ex}  Substrate & Fused silica, 0.8 mm thickness \\
\rule[-1ex]{0pt}{3.5ex}  RoC at front surface & $0.310$ mm \\
\rule[-1ex]{0pt}{3.5ex}  RoC at rear surface & $1.075$ mm \\
\rule[-1ex]{0pt}{3.5ex}  Effective focal length & $0.641$ mm \\
\rule[-1ex]{0pt}{3.5ex}  Backfocal distance & $0.105 +0.025/-0.010$ mm \\
\rule[-1ex]{0pt}{3.5ex}  F-number & $5.087$ \\
\rule[-1ex]{0pt}{3.5ex}  Subaperture size & $0.126$ mm \\
\rule[-1ex]{0pt}{3.5ex}  Active area size & $8.190 \times 8.190$ mm ($65 \times 65$ subapertures) \\
\rule[-1ex]{0pt}{3.5ex}  Entire size & $12.078 \times 10.062$ mm \\
\hline
\end{tabular}
\end{center}
\end{table} 

\subsection{Mechanical Integration}
\label{sec:mechdesign}

\begin{figure}
  \centering
  \includegraphics[width=0.95\linewidth]{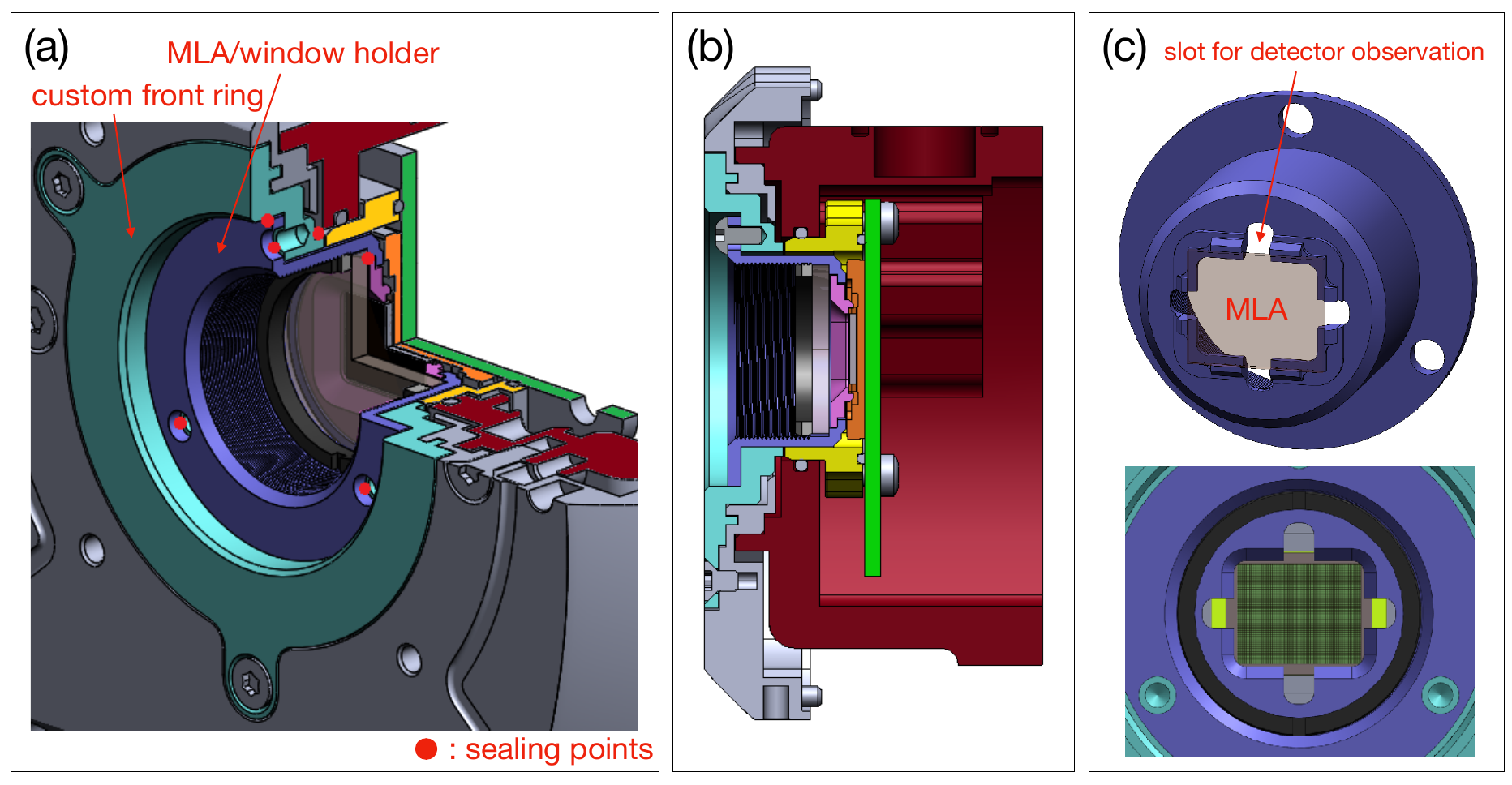}
  \caption{(a) Cross-sectional view of the custom front-end design. (b) Full cross-section of the front end attached to the C-BLUE 2 camera, viewed normal to the cut plane. The colors of the parts are the same as in panel (a). (c) Enlarged view of the MLA/window holder. The holder has four slots to observe the detector plane directly.}
  \label{fig:mechDesign}
\end{figure}

The integration of the MLA with the detector requires a compact mechanical design and high alignment precision. This is prompted by the extremely short $0.105\,\text{mm}$ backfocal length of the MLA, as defined by the optical design. To address this, we developed a custom mechanical interface by redesigning the front-end of the C-BLUE 2 camera, allowing the MLA to be positioned in close proximity to the detector. The designed parts are illustrated in \autoref{fig:mechDesign}. The MLA/window holder is the component that directly supports the MLA via adhesive bonding. The custom front ring replaces the original camera front-end and serves as the mounting base for the MLA/window holder. Precise alignment of the MLA relative to the detector is achieved by adjusting the relative position of the holder within the custom front ring. Additionally, four slots are provided around the MLA on the holder. These serve as inspection windows to verify the detector position during alignment without optical interference by the MLA.

Due to the short backfocal length, it was also necessary to remove a glass cover originally integrated onto the IMX425LLJ sensor. This cover is a standard feature of the IMX425LLJ, designed to protect the sensor from humidity and dust. The removal process was performed by FLI. To compensate for the loss of the detector protection functionality, we implemented a sealing strategy where a new protective window is installed in front of the MLA after alignment. The protective window is inserted into the MLA/window holder and held in place by a threaded window retaining ring. The internal volume is then filled with dry nitrogen to prevent condensation during detector cooling.

\section{Verification of each component}

Following the design described in the previous section, we present the characterization of our key components, the C-BLUE 2 camera from FLI and the custom-designed MLA manufactured by Jenoptik \texttrademark\ (Jena, Germany) prior to their integration as a SH-WFS system.

\subsection{Detector Cosmetics}
\label{sec:detcosmetics}

The IMX425LLJ sensor was integrated by the FLI team into a C-BLUE 2 camera body after the glass cover on the sensor surface had been removed. To verify the detector performance, we conducted a series of tests, assessing gain, readout noise, linearity, dark current, and cosmetics quality. In general, these fundamental performance characteristics were found to be consistent with the results previously presented by Gach et al. \cite{gach2022c} and Ke et al. \cite{Zibo2022}. 

We present the test results for the sensor cosmetics quality specifically here, since the primary difference in the detector used for this prototyping is the removal of the sensor glass cover. The sensor cosmetics defects were derived from flat-illuminated data acquired after mounting the MLA onto the C-BLUE 2 camera. A diffuser was placed in front of the camera to scatter the light in all directions, ensuring that each lenslet in the MLA was fully illuminated.

\begin{figure}
    \centering
    \includegraphics[width=0.6\linewidth]{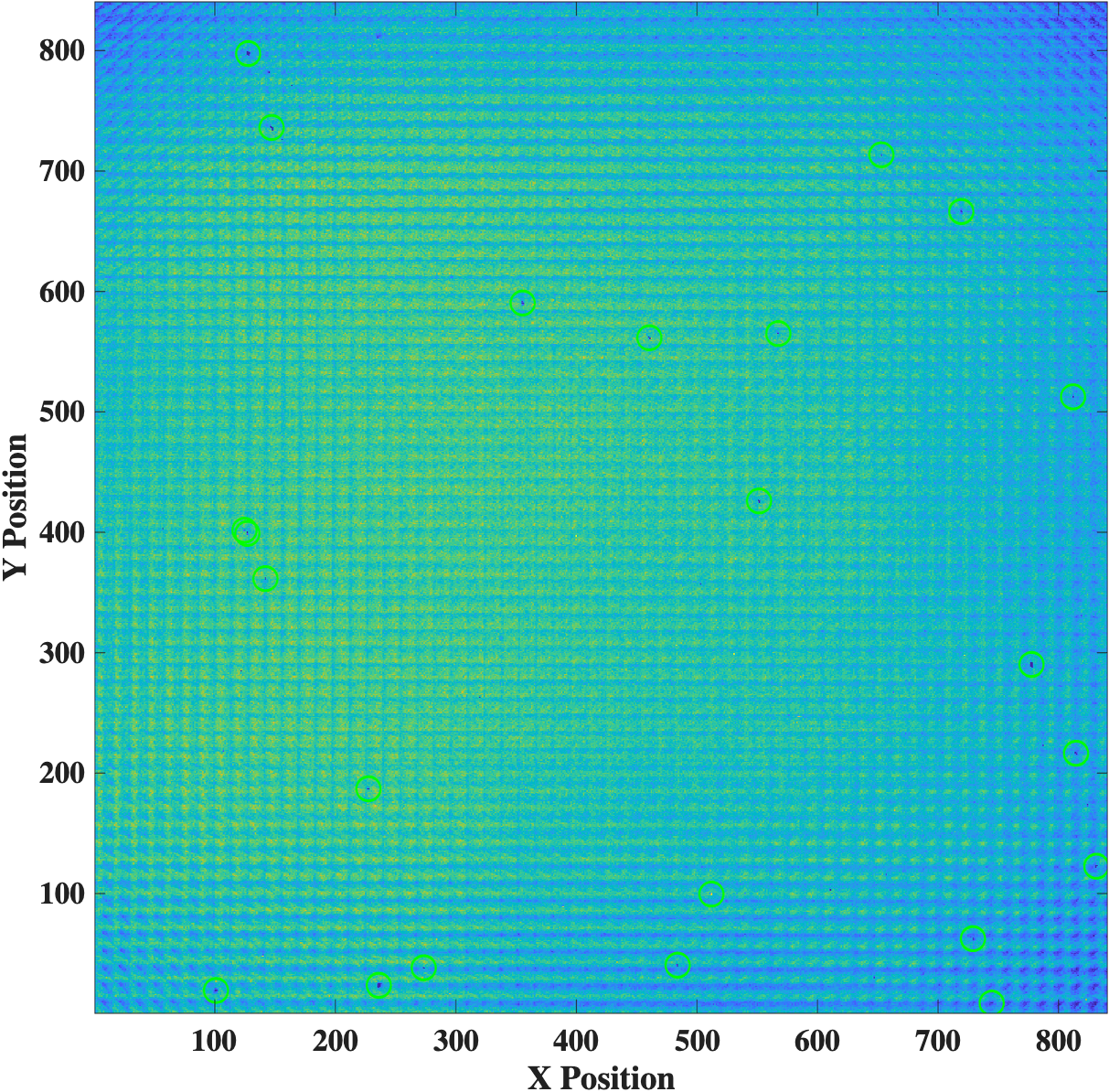}
    \caption{Flat-field image of the central $840 \times 840$ pixel region of the detector, corresponding to $60 \times 60$ subapertures of $14 \times 14$ pixels, acquired with the MLA mounted in front of the detector and illuminated through a diffuser. The grid pattern is the imprint of the MLA. Inoperable pixel clusters, defined as two or more contiguous inoperable pixels, are circled in green.}
    \label{fig:badclusters}
\end{figure}

An 840 $\times$ 840 pixel region of the illuminated sensor is shown in \autoref{fig:badclusters}. This region corresponds to 60 $\times$ 60 subapertures with 14 pixels per subaperture.
Some non-uniformity of illumination was observed but did not affect our specific measurements because our primary objective here is to identify localized and high spatial frequency pixel defects, such as hot or bad pixels.
Our analysis identified 136 inoperable pixels corresponding to 0.02\% of the total number of pixels, confirming that the requirement of less than 0.1\% is satisfied. Since the flat-field data were acquired with the MLA mounted in front of the detector, some of the identified defects may be caused by contaminants on the MLA surface rather than by the detector itself. The numbers of inoperable pixels and clusters reported here should therefore be regarded as upper limits for the detector defects.

Furthermore, the areas enclosed by green circles in \autoref{fig:badclusters} indicate the locations of inoperable pixel clusters, where two or more inoperable pixels are contiguous. The requirement on inoperable pixel clusters in \autoref{tab:requirements} is defined so that fewer than 1\% of the subapertures contain an inoperable pixel cluster within the 14 $\times$ 14 pixel area. We therefore evaluated the measured clusters directly against this criterion, which corresponds to 36 of the 3600 subapertures. 22 clusters were detected, and they are contained in 22 subapertures, corresponding to 0.6\% of the total. Consequently, the requirement for clusters was also satisfied. 

\subsection{Microlens Array Cosmetics}
\label{sec:mlacosmetics}

The MLA was fabricated by Jenoptik based on the design specifications presented in \autoref{tab:mlaDesign}. The lens patterns were generated on a large fused silica substrate using a photolithography process. During the manufacturing stage, the radius of curvature (RoC) and surface root-mean-square (RMS) error were measured by the vendor at ten random locations across the substrate before the individual MLAs were cut out. The mean and standard deviation of the measured RoC were $0.3063 \pm 0.0010$\,mm for the front surface and $1.0753 \pm 0.0133$\,mm for the rear surface, compared with the design values of 0.310\,mm and 1.075\,mm listed in \autoref{tab:mlaDesign}. The mean surface RMS error was 11\,nm for the front surface and 8\,nm for the rear surface. Subsequently, sixteen individual MLAs were extracted and delivered.

\begin{figure}
    \centering
    \includegraphics[width=0.95\linewidth]{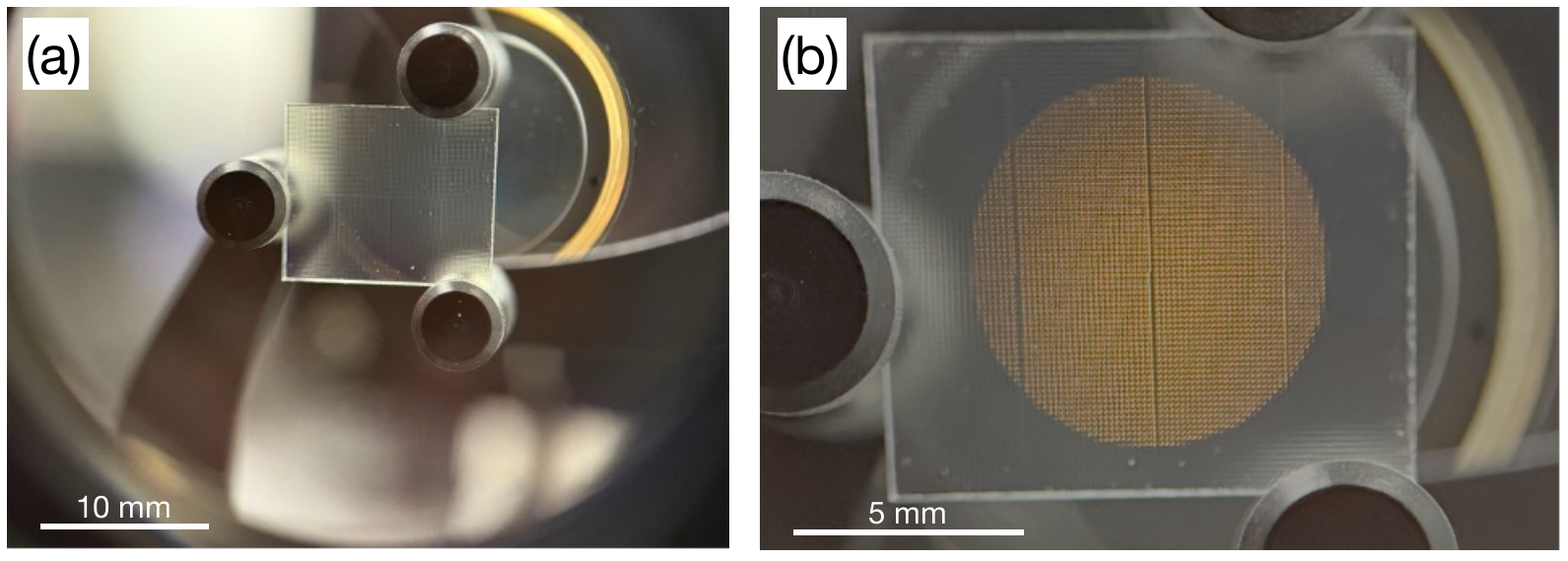}
    \caption{(a) Selected MLA mounted for the subsequent optical throughput and spot size tests. (b) Close up view of the MLA with a collimated laser introduced. One horizontal and three vertical stitch lines can be observed.}
    \label{fig:stitchLines}
\end{figure}

All 16 MLAs were visually inspected using a microscope to check the lenslet layout and the presence of any physical defects or scratches. The readings of the motorized stage used to move the microscope across the MLA confirmed that the lenslet pitch was close to the design value of 126\,$\mu$m. Since the alignment of the MLA on the stage and the positioning accuracy of the stage were not characterized, the pitch was measured precisely later from the spot separation on the detector, as described in \S\ref{sec:spotsize}. Based on the visual inspection, one of the MLAs was then selected and used for the optical throughput and spot size tests, as well as for the subsequent assembly and optical verification described in the following sections. While no major deviations from the design requirements were observed, the inspection revealed linear discontinuities at the boundaries between certain microlenses within each MLA, as shown in panel (b) of \autoref{fig:stitchLines}. These artifacts were identified as stitching errors resulting from the size limitations of the exposure mask used in the photolithography process. Since the active area of each MLA, $8.19 \times 8.19$\,mm, is larger than the maximum area that can be patterned in a single exposure, the lenslet pattern of each MLA was formed by stitching multiple exposures together, resulting in these linear artifacts at the boundaries between the exposure fields. 

It was confirmed that the microlenses immediately adjacent to these stitching lines exhibit degraded optical performance compared to those in the unaffected regions. Their spots are distorted, with a sidelobe extending toward one side. Although this extension is limited to one or two pixels under the undersampled condition of the optical system, the resulting asymmetric spot shape prevents reliable spot shape fitting, and these subapertures are therefore excluded from the spot size analysis in \S\ref{sec:spotsize}. Since these artifacts originate from the size limit of the exposure mask rather than from the lenslet design, they can be removed by changing the fabrication process. For the final instrument, a custom large-format mask that covers the entire $8.19 \times 8.19$\,mm active area in a single exposure would eliminate stitching within the clear aperture. Jenoptik has confirmed that MLAs without stitching can be manufactured in this way. Nevertheless, since the primary objective of this prototyping phase is to validate the overall system feasibility of the relay-optics-free configuration and to establish assembly and alignment methodology, these localized effects were regarded as acceptable in this prototyping activity.

\section{Detector-MLA assembly and alignment}

This section focuses on the methodology of the assembly and alignment between the detector and the MLA. First, we introduce the mechanical components and the experimental setup utilized in this process, followed by a detailed description of the assembly and alignment procedures. Finally, we describe the internal sealing and drying methods implemented for the subsequent cooling of the detector.

\subsection{Mechanical Interface Parts}
\label{sec:mechparts}

\begin{figure}
  \centering
  \includegraphics[width=0.95\linewidth]{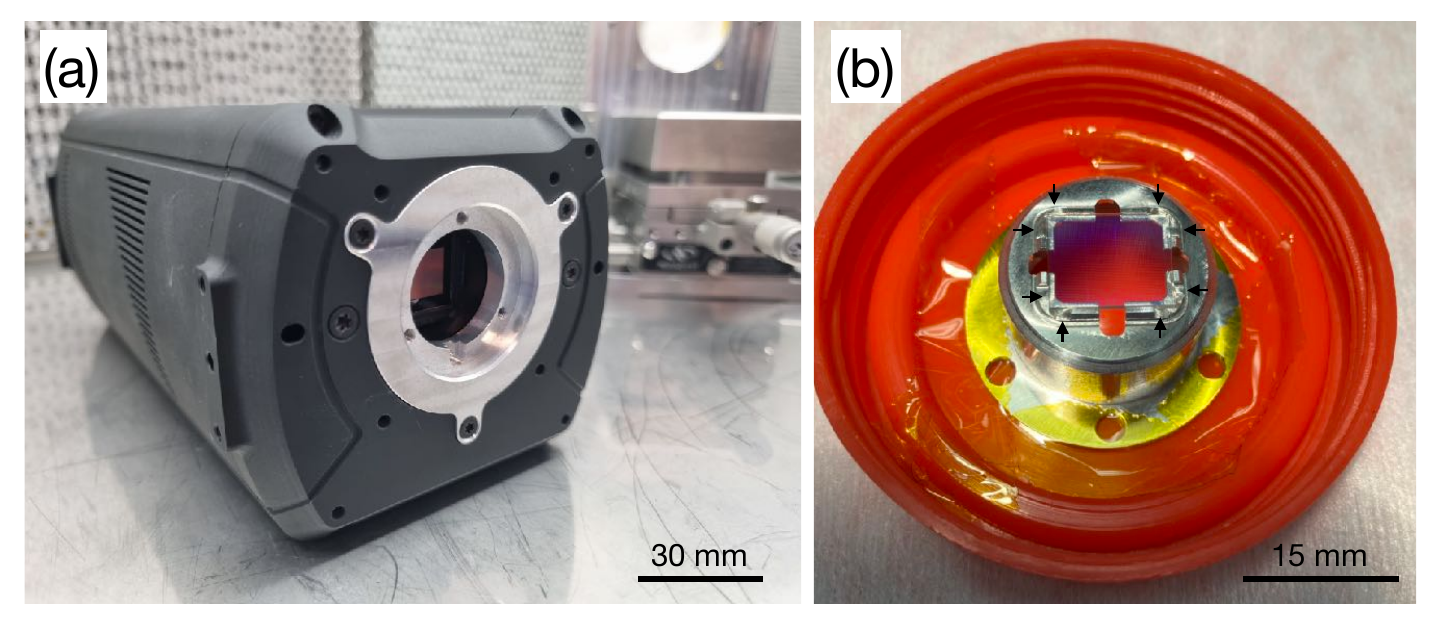}
  \caption{(a) Custom front ring attached to the C-BLUE 2 camera body. (b) MLA/window holder with the selected MLA glued on top. The arrows indicate the eight bonding points.}
  \label{fig:actualParts2}
\end{figure}

The custom front-end serves as a critical mechanical interface, enabling the close proximity of 0.105 mm between the MLA to the detector. The components fabricated from aluminum A6063 based on the mechanical design described in \S\ref{sec:mechdesign} are shown in \autoref{fig:actualParts2}. Prior to alignment, the original front ring of the C-BLUE 2 camera supplied by FLI was replaced with the custom front ring. The MLA selected in \S\ref{sec:mlacosmetics} was secured to the MLA/window holder. For this purpose, we used a UV-curable adhesive (Norland Optical Adhesive NOA63) at eight points around the perimeter, bonding the sides of the MLA to the holder surface. Two bonding points were placed on each side of the MLA, as indicated by the arrows in panel (b) of \autoref{fig:actualParts2}.

\subsection{Environment for Assembly and Alignment}

\begin{figure}
  \centering
  \includegraphics[width=0.95\linewidth]{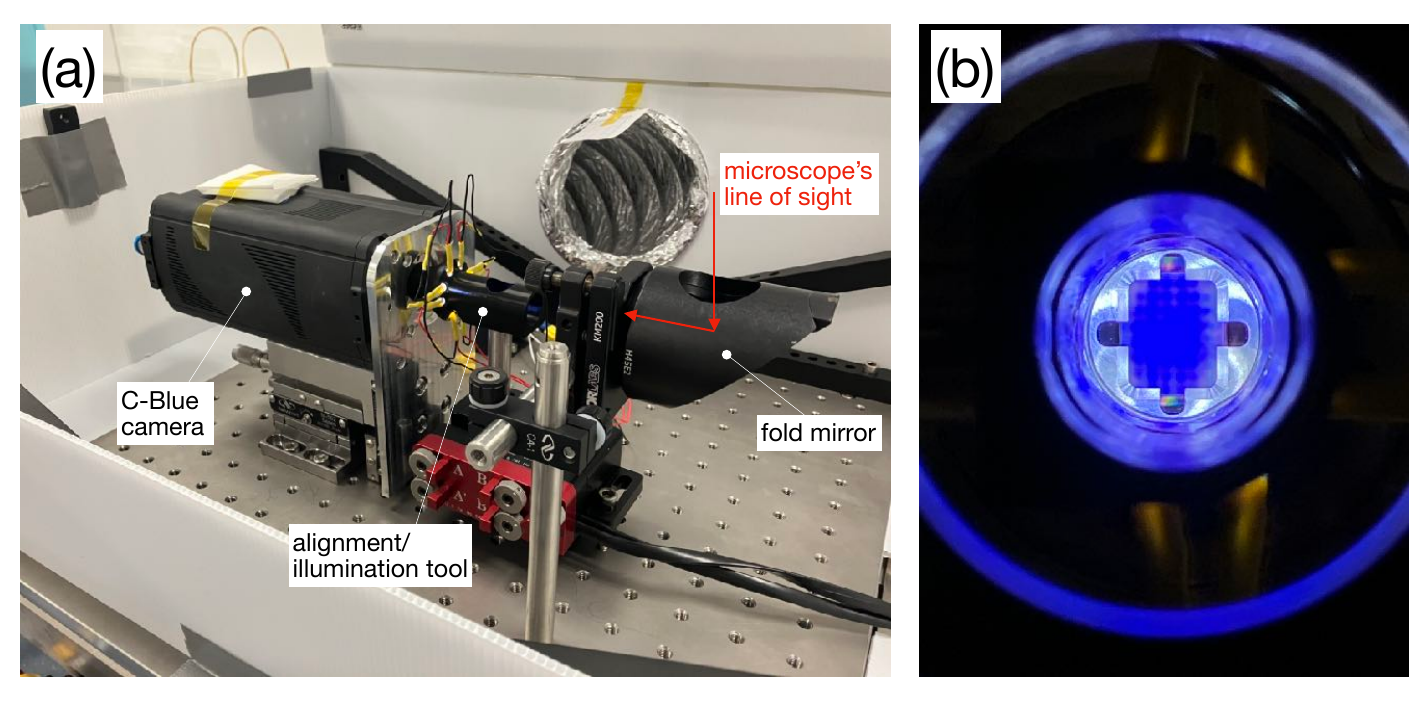}
  \caption{(a) Laboratory setup of installation and alignment. The MLA with its holder is supported by the alignment/illumination tool and inserted in the C-BLUE 2 camera body. The fold mirror and the detector are placed on the motorized optical breadboard shown in this picture, while the microscope mounted above the breadboard is outside the picture. (b) Picture of the MLA seen through the alignment/illumination tool.}
  \label{fig:alignmentStation}
\end{figure}

The detector-MLA alignment was performed using the laboratory setup shown in panel (a) of \autoref{fig:alignmentStation}. A fixed-focus laboratory microscope, QM100 from Questar \texttrademark\ (New Hope, PA, USA), mounted on a motorized vertical stage, was used for microscopic inspection of the detector and MLA surfaces. 
Beneath the microscope, a motorized optical breadboard, which can translate in two orthogonal directions to the microscope's line of sight, was placed.
A 2-inch fold mirror was placed to redirect the microscope’s line of sight, with the detector placed beyond the mirror on a three-axis translation stage. The fold mirror had tip–tilt adjustment functionality, enabling alignment such that the microscope’s line of sight was perpendicular to the detector plane. The perpendicularity was verified by translating the breadboard and confirming that all four corners of the detector were in focus without changing the height of the fixed-focus microscope. Scanning of the detector plane was achieved by translating the entire optical breadboard, together with the fold mirror and the detector, beneath the fixed microscope. In order to reduce dust contamination during alignment, the breadboard was enclosed by white plastic panels, and filtered air from a laboratory laminar-flow system was supplied into the enclosure, creating a continuous airflow in one direction.

\subsection{Assembly and Alignment}
\label{sec:alignment}

Achieving the required alignment for this relay-optics-free configuration presents significant technical challenges. Specifically, the MLA must be positioned at a surface separation of 105 $\mu$m within the backfocal distance tolerance of +25/$-$10 $\mu$m given in \autoref{tab:mlaDesign}, which corresponds to a total focal tolerance of 35 $\mu$m. The tilt of the MLA relative to the detector is limited by the same focal tolerance, because the separation must stay within this tolerance over the entire active area of 8.19 mm. In contrast, no strict numerical tolerances were imposed on the lateral position and the clocking angle of the MLA, because static offsets of the spot positions are calibrated with the reference spot positions of the SH-WFS. Note that the ``Lenslet Array Position'' requirement in \autoref{tab:requirements} concerns the stability of the MLA position over time rather than the alignment accuracy. The lateral position and clocking angle were adjusted so that the MLA edges were aligned with and parallel to the detector edges under the microscope, as described below. Since these requirements cannot be achieved by simply mounting the MLA with standard optomechanical mounts, we developed a dedicated alignment methodology and tooling, in which a commercial five-axis piezo positioner is combined with a custom alignment and illumination tool and in-situ microscopic inspection of both the MLA and detector edges.

\begin{figure}
  \centering
  \includegraphics[width=0.95\linewidth]{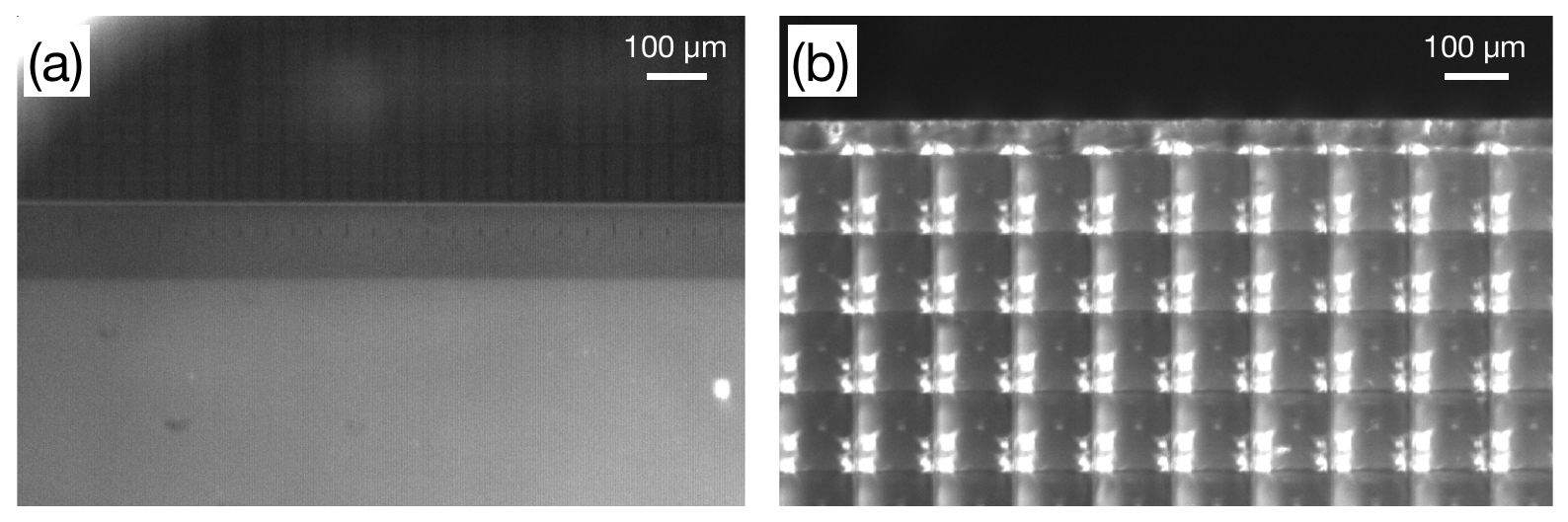}
  \caption{(a) Microscopic view of the detector edge. The light grey region at the bottom of the image represents the light-receiving area, while the grey region in the middle is covered with an optical shade mask located immediately outside the light-receiving area. The black reference notches used for the lateral and rotational alignment, patterned every 5 pixels (45 $\mu$m) with longer marks every 50 pixels, are visible on this shade mask region. The dark region at the top contains the circuits for signal processing. (b) Microscopic view of the MLA edge. Each square region corresponds to a microlens, and this image shows ten microlenses arranged horizontally.
  }
  \label{fig:microscopicView}
\end{figure}

For assembly, the MLA/window holder was mounted on a custom-designed, 3D-printed alignment/illumination tool. This tool was integrated with a five-axis Picomotor-actuated positioner, New Focus 8081 (Newport), which has a linear resolution better than 30\,nm and allows fine adjustment of the MLA position while the MLA and detector edges are observed under the microscope. The tool also provides uniform illumination via eight LEDs arranged around its side for microscope inspection of both the MLA and detector surfaces. Before insertion, both surfaces were cleaned using ionized dry nitrogen. An image taken through this custom tool is shown in panel (b) of \autoref{fig:alignmentStation}. The MLA holder includes four strategically placed slots, allowing direct visualization of the detector's edges, which is a critical feature for verifying the alignment in situ. Microscope images of the detector and MLA edges are shown in \autoref{fig:microscopicView}. Because the MLA and detector are located at different positions along the microscope's line of sight, they were observed alternately by precisely adjusting the microscope height.

While the detector-MLA separation and parallelism are defined by the mechanical tolerances of the holder, achieving the necessary lateral and rotational precision remained a primary challenge. To do the lateral and rotational alignment, we utilized black reference notches patterned on the detector edge every 5 pixels (45 $\mu$m), with longer marks every 50 pixels, which are visible in panel (a) of \autoref{fig:microscopicView}. Given the MLA pitch of 126 $\mu$m, 28 notches correspond to 10 microlenses. By comparing the MLA and detector edges at the four slot positions, lateral alignment was performed using the positioner so that the MLA edges coincided with the reference notches on the detector. Rotational alignment was achieved manually by inserting an Allen key into the clearance holes of the MLA holder and applying small adjustments. After final positioning, the MLA holder was secured to the custom front ring using three screws. Although a slight rotation shift occurred during tightening, it was monitored under the microscope through one of the slots while the screws were tightened, and the MLA edges were checked against the reference notches at all four slots after tightening. The residual rotation after tightening was below the level detectable by this visual inspection, and no rotation of the spot grid was observed in the spot images described in \S\ref{sec:spotsize}. Since this procedure relies on visual inspection, a setup that allows quick switching between the alignment and the optical performance tests would be desirable for the alignment of the final instrument.

\subsection{Sealing and Dry-Nitrogen Purging}
\label{sec:sealing}

To ensure stable operation with a negligible dark current, the detector has to be cooled to less than -10 $^\circ$C. Consequently, the internal cavity created by the MLA assembly must be thoroughly purged with dry nitrogen to prevent condensation on the sensor surface. Maintaining a strictly moisture-free environment is critical, as even small amounts of frost could degrade the wavefront sensing performance or damage the detector.

\begin{figure}
  \centering
  \includegraphics[width=0.9\linewidth]{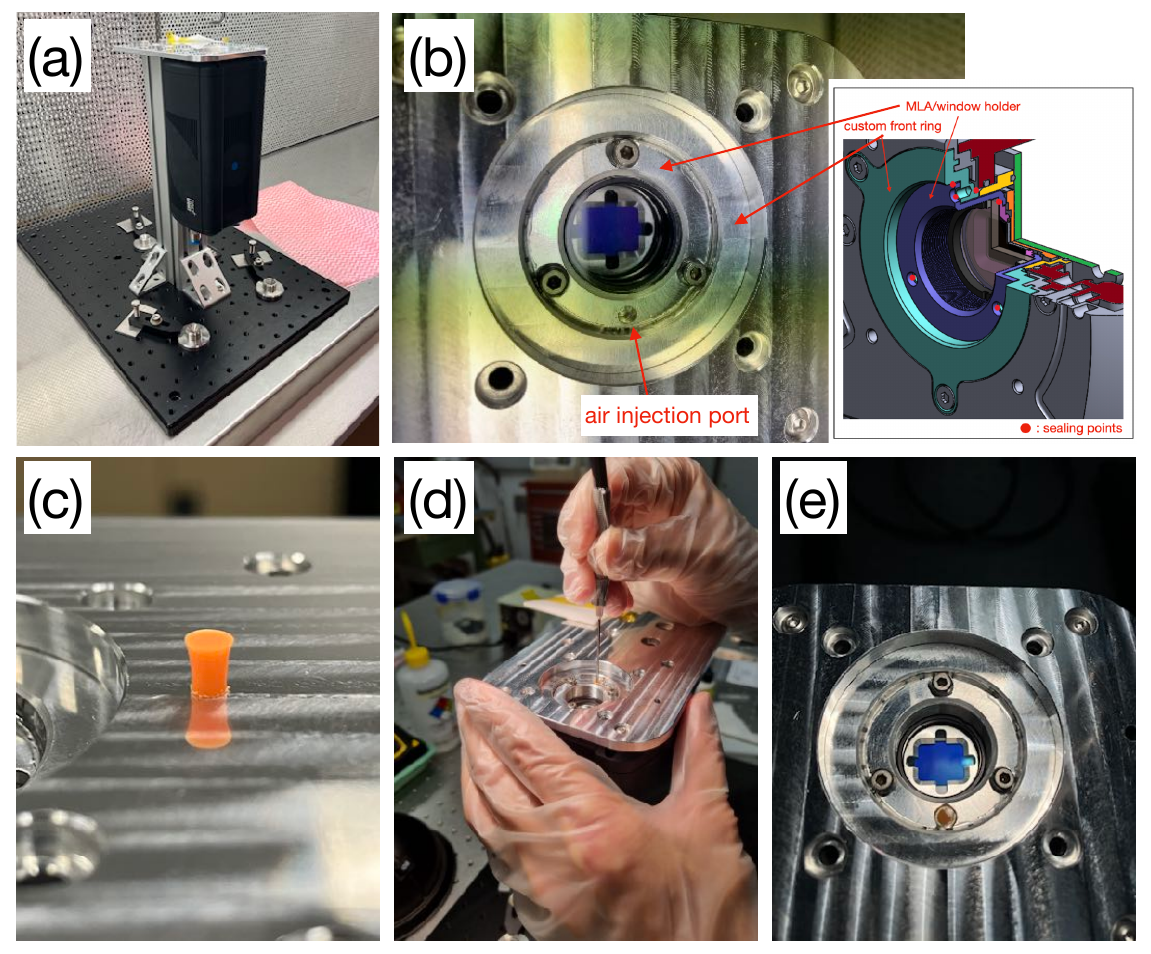}
  \caption{Procedure of detector sealing and nitrogen purging. A temporary plate used to fix the camera to the vertical stand is visible in all panels, although it is not included in the CAD model inset in panel (b). (a) Orientation of the detector during the sealing process. (b) Close-up of the air-injection port on the MLA/window holder. (c) Silicone cap placed on the top plate for illustration before insertion. The cap was subsequently inserted into the port and bonded with UV-curable adhesive. (d) Dry-nitrogen purging process. Dry nitrogen is injected via a syringe, displacing the internal air through the gap around the loosened protective window. (e) Final sealing, where the protective window is secured and the injection port is hermetically sealed with UV-curable adhesive.}
  \label{fig:nitrogen}
\end{figure}

The procedure for detector sealing and the subsequent dry-nitrogen purging process is illustrated in \autoref{fig:nitrogen}. After the alignment was finalized, the camera was positioned with the detector facing upward (panel a). To create an airtight enclosure, the gap between the MLA/window holder and the custom front ring was sealed using the UV-curable adhesive. This sealing was performed in multiple stages to ensure structural integrity and prevent any moisture ingress during cooling. Additionally, adhesive was applied around the screws securing the holder to eliminate potential leak paths.

The MLA/window holder features a dedicated air-injection port, which serves as the primary pathway to the internal detector volume (panel b). A silicone cap, shown in panel (c) before insertion, was fitted into this port and bonded with UV-curable adhesive to provide a resealable interface. A syringe with a fine needle was then used to displace the internal air with dry nitrogen (panel d). During this process, the nitrogen flowed through the four observation slots and exited through the slightly loosened protective window. The outward displacement of the window provided a positive indication of successful internal pressurization and purging. Immediately following the purge, the protective window was secured by tightening the window retaining ring, and the needle was withdrawn. Although the silicone cap is designed to be self-sealing, an additional layer of UV-curable adhesive was applied over the puncture site to guarantee a long-term, airtight seal (panel e).

\section{Optical Verification of the Single-channel wavefront sensor}

\subsection{Optical Test Setup}
\label{sec:testsetup}

\begin{figure}
  \centering
  \includegraphics[width=0.95\linewidth]{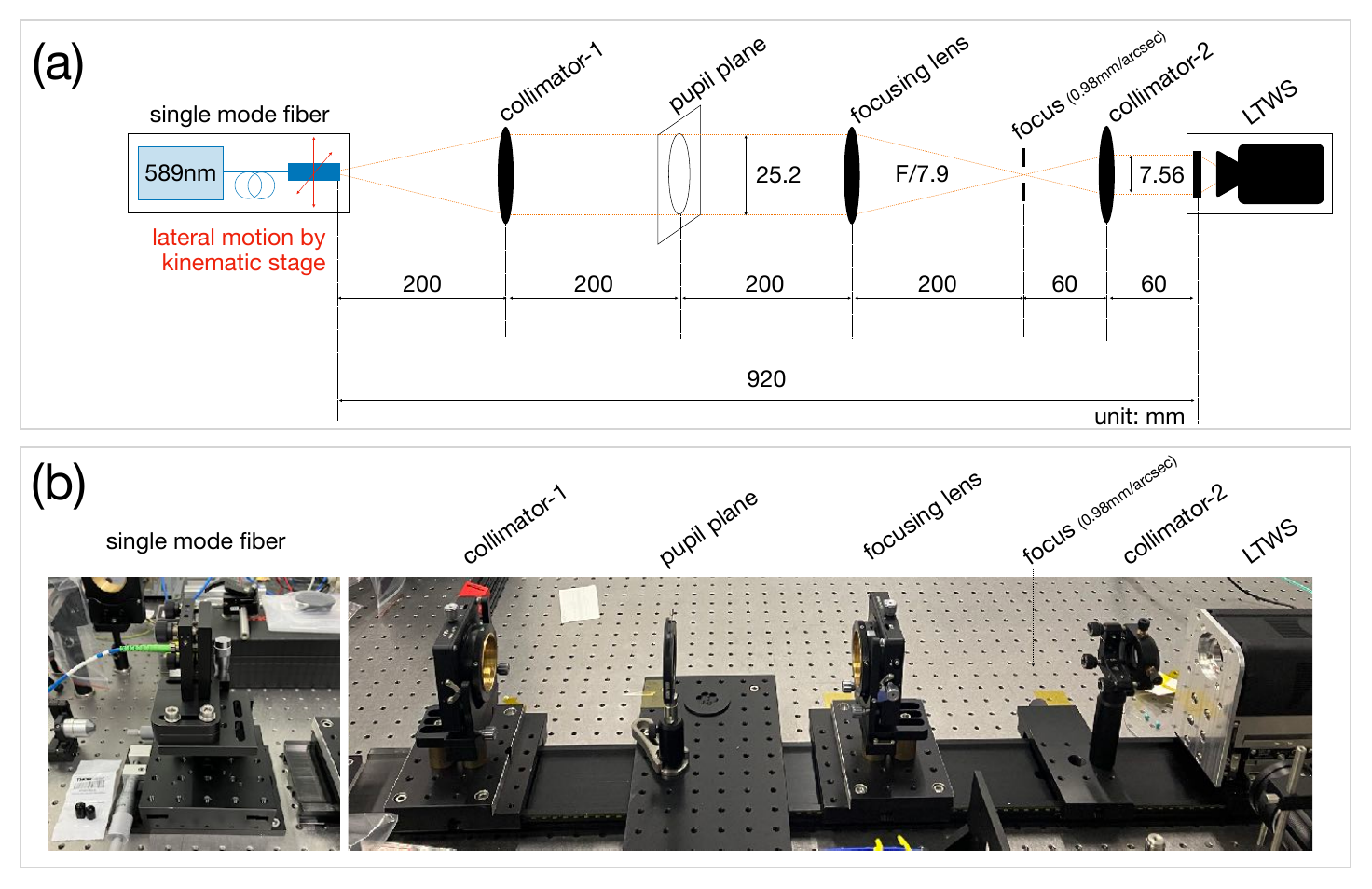}
  \caption{Laboratory optical setup used to evaluate the optical performance of the prototype SH-WFS. (a) Schematic diagram of the optical setup. (b) Actual pictures of the optical setup.}
  \label{fig:testsetup}
\end{figure}

After the assembly and alignment, we conducted fundamental optical tests to characterize the system as a SH-WFS. Calibration and characterization methods for SH-WFSs have been extensively studied in the context of optical metrology, including the determination of the reference spot positions and the systematic errors caused by imperfections of the MLA and its misalignment with respect to the image sensor \cite{chernyshov2005calibration, bautsch2020traceable}. In this work, we focus on the parameters directly relevant to the LGS wavefront sensing in the GMT-LTAO, namely the spot size, spot separation, pixel scale, and FoV. 
The schematic diagram and laboratory setup are shown in \autoref{fig:testsetup}. 
A $\lambda=589$ nm laser coupled into a single-mode fiber was used as the light source. The output beam from the fiber was introduced into a 4-F optical system that simulates the telescope optics. 
Although the pupil plane of the 4-F system can host a mask simulating the GMT pupil, the mask was removed for the tests presented in this paper to uniformly illuminate the entire lenslet array.
The light passing through the focal plane of the 4-F system was subsequently collimated by a second collimator lens and introduced into the SH-WFS.
Details of each optical component are summarized in \autoref{tab:testsetup}.

To confirm the resulting pixel scale with high precision, the single-mode fiber tip was mounted on a manual XY translation stage with micrometer heads (Mitutoyo) for controlled translation in the plane orthogonal to the optical axis. 
Although a 4-F system is nominally a one-to-one relay, actual magnification can deviate from unity due to subtle alignment errors in the laboratory optics. Therefore, we performed a direct calibration by temporarily placing the USB camera listed in \autoref{tab:testsetup} directly at the 4-F focus to measure the actual beam displacement. The reference data recorded a total spot displacement of 6.02 mm for the 6.0 mm source movement, confirming that the 4-F optical system operates as a 1:1 relay with high fidelity with a measured magnification of 1.003. Because the camera sensor was placed at the focal plane without any intermediate optics, the spot displacement was measured directly in units of the sensor pixel size of 3.45\,$\mu$m. With the small pixel size and centroiding at a sub-pixel level, the displacement over 6 mm was determined with an uncertainty of approximately 1\,$\mu$m. The micrometer heads have a graduation of 10\,$\mu$m, and the reproducibility of setting them is estimated to be about 2\,$\mu$m. Given the plate scale of 0.979 mm/arcsec at the 4-F focal plane, which is determined by the focal length of the second collimator lens and the pupil diameter of 7.56 mm on the MLA, the 6.02 mm spot displacement corresponds to moving the source 6.15 arcsec off-axis on the sky. This calibrated value serves as the baseline for calculating the pixel scale and FoV of the SH-WFS in the following analysis.

\begin{table}
\caption{Optics details used in the experimental setup.} 
\label{tab:testsetup}
\begin{center}       
\begin{tabular}{lllp{0.36\linewidth}}
\hline
\rule[-1ex]{0pt}{3.5ex}  Component & Product name & Manufacturer & Description \tabularnewline
\hline\hline
\rule[-1ex]{0pt}{3.5ex}  Laser source & MSL-U-589-5mW & \begin{tabular}[t]{@{}l@{}}Changchun -\\ New Industries\end{tabular} & \raggedright 589 nm laser coupled into a single-mode fiber \tabularnewline
\rule[-1ex]{0pt}{3.5ex}  Collimator 1 & ACT508-200-A & Thorlabs & \raggedright Collimates the fiber output, $f=200$~mm \tabularnewline
\rule[-1ex]{0pt}{3.5ex}  Focusing lens & ACT508-200-A & Thorlabs & \raggedright Forms the focal plane of the 4-F system, $f=200$~mm \tabularnewline
\rule[-1ex]{0pt}{3.5ex}  Collimator 2 & AC254-060-A & Thorlabs & \raggedright Collimates the beam into the SH-WFS, $f=60$~mm \tabularnewline
\rule[-1ex]{0pt}{3.5ex}  Relay lens 1 & \begin{tabular}[t]{@{}l@{}}Super-Takumar -\\ 1:1.8/55\end{tabular} & Asahi Opt. Co. & \raggedright MLA-side camera lens for the spot size test of the individual MLA, $f=55$~mm \tabularnewline
\rule[-1ex]{0pt}{3.5ex}  Relay lens 2 & \begin{tabular}[t]{@{}l@{}}Tele-Takumar -\\ 1:5.6/200\end{tabular} & Asahi Opt. Co. & \raggedright USB-camera-side camera lens for the spot size test of the individual MLA, $f=200$~mm \tabularnewline
\rule[-1ex]{0pt}{3.5ex}  USB camera & \begin{tabular}[t]{@{}l@{}}Grasshopper3 -\\ GS3-U3-50S5M\end{tabular} & Point Grey Research & \raggedright Pixel scale calibration and spot size test of the individual MLA \tabularnewline
\hline
\end{tabular}
\end{center}
\end{table}

\subsection{Spot Size and Separation}
\label{sec:spotsize}

\begin{figure}
  \centering
  \includegraphics[width=\linewidth]{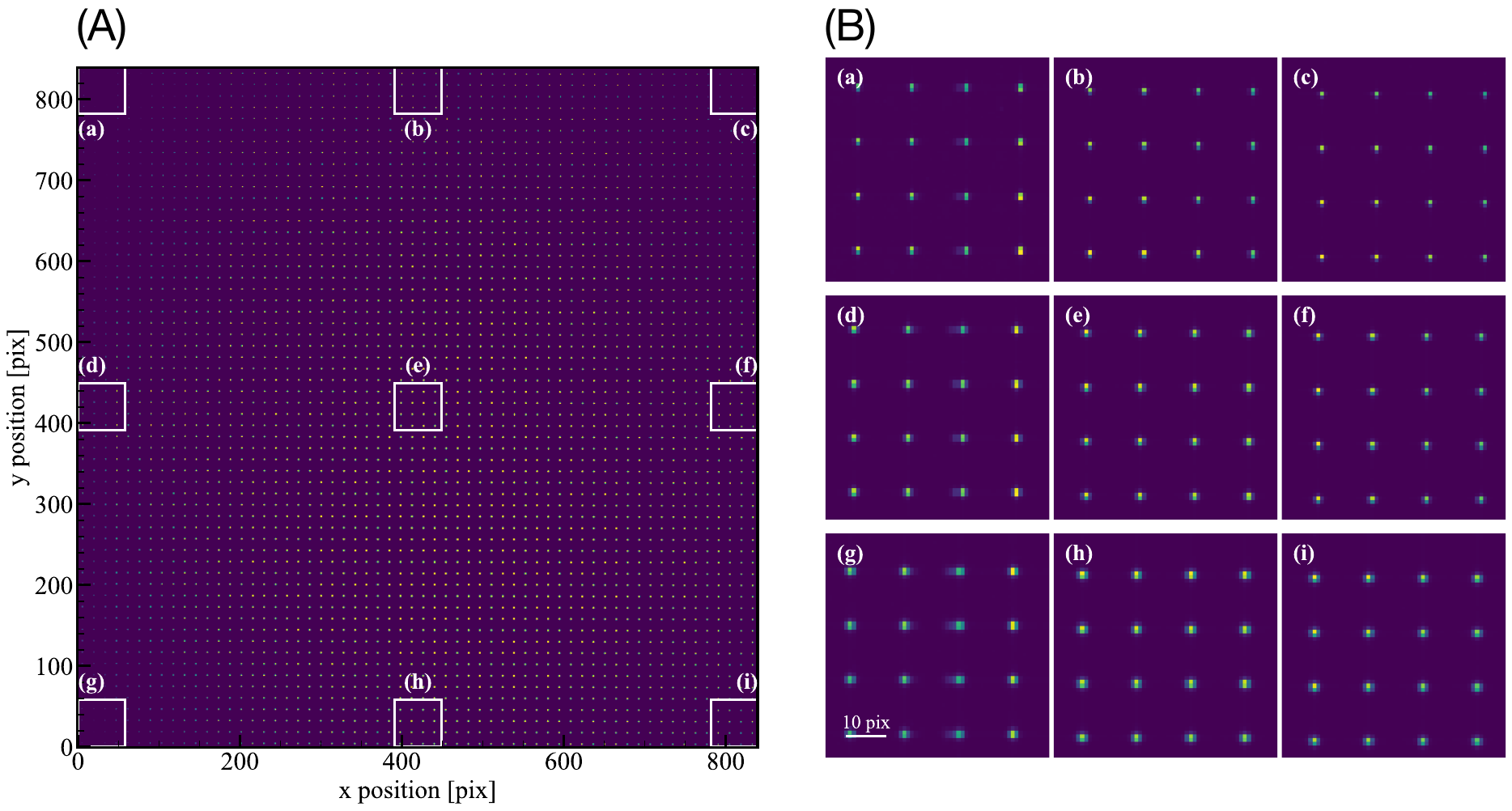}
  \caption{(A) Shack-Hartmann spot image of the central 60x60 spots on the detector. (B) Close-up view of the nine different locations of the detector, corresponding to the white square areas of the left panel (a-i).}
  \label{fig:spotimage}
\end{figure}

Using the optical setup, we first evaluated the alignment of the MLA with respect to the detector by measuring the spot size formed on the C-BLUE 2 camera. 
\autoref{fig:spotimage} shows an image of the central $60\times60$ spots on the detector, along with magnified views of the nine subregions extracted from different locations, shown as nine white squares on the left panel. 
From this comparison, it is evident that the spots appear more extended in the lower part of the image than in the upper part. 

We then quantitatively investigated the full width half maximum (FWHM) of each spot by fitting their two-dimensional profiles.
It should be noted that the spots are undersampled in this configuration. 
To measure the intrinsic spot size of the MLA, the selected MLA was placed in the optical setup shown in \autoref{fig:testsetup} in place of the LTWS before it was assembled with the detector. The spots formed by the MLA were magnified by a factor of 3.6 with a relay of two camera lenses with focal lengths of 55\,mm and 200\,mm, and imaged onto the USB camera listed in \autoref{tab:testsetup}, which has a pixel size of 3.45\,$\mu$m. Because of this magnification, the measurement was limited to 285 spots in a $15 \times 19$ array near the center of the MLA. The on-sky FWHM of these spots was $0.341 \pm 0.035$ arcsec, whereas the designed on-sky pixel scale of the LTWS is 0.857 arcsec per pixel.
Due to the undersampling effect, identifying the most appropriate spot profile model is not straightforward. 
Therefore, to estimate the spot size accurately, three types of spot shape models were assumed: (1) two-dimensional Gaussian profile, (2) point spread function (PSF) from a rectangular aperture, and (3) combination of the above two models, as shown in the equations below. 
\begin{align}
f(x, y) = A& \exp \left[ -\frac{(x - \mu_x)^2}{2\sigma_x^2} - \frac{(y - \mu_y)^2}{2\sigma_y^2} \right] + C, \\
f(x, y) = A&\ 
{\mathrm{sinc}\!}^2\left( a (x-\mu_x) \right)\ 
{\mathrm{sinc}\!}^2\left( b (y-\mu_y) \right) + C, \\
f(x, y) = A&
\exp \left[ -\frac{(x - \mu_x)^2}{2\sigma_x^2} - \frac{(y - \mu_y)^2}{2\sigma_y^2} \right] \\ \nonumber
& \cdot{\mathrm{sinc}\!}^2\left( a (x-\mu_x) \right){\mathrm{sinc}\!}^2\left( b (y-\mu_y) \right) + C,
\end{align}
where $f(x,y)$ is the two-dimensional profile of each spot, $(\mu_x, \mu_y)$ is the center coordinate of the spot, $(\sigma_x, \sigma_y)$ is the width parameters of the Gaussian profile, $\mathrm{sinc} (x) = \mathrm{sin}(x)/x$, $(a,b)$ is the width parameters of the rectangular aperture PSF, $A$ is the amplitude, and $C$ is a constant offset that accounts for the residual background level around each spot after the bias subtraction.

\begin{figure}
  \centering
  \includegraphics[width=\linewidth]{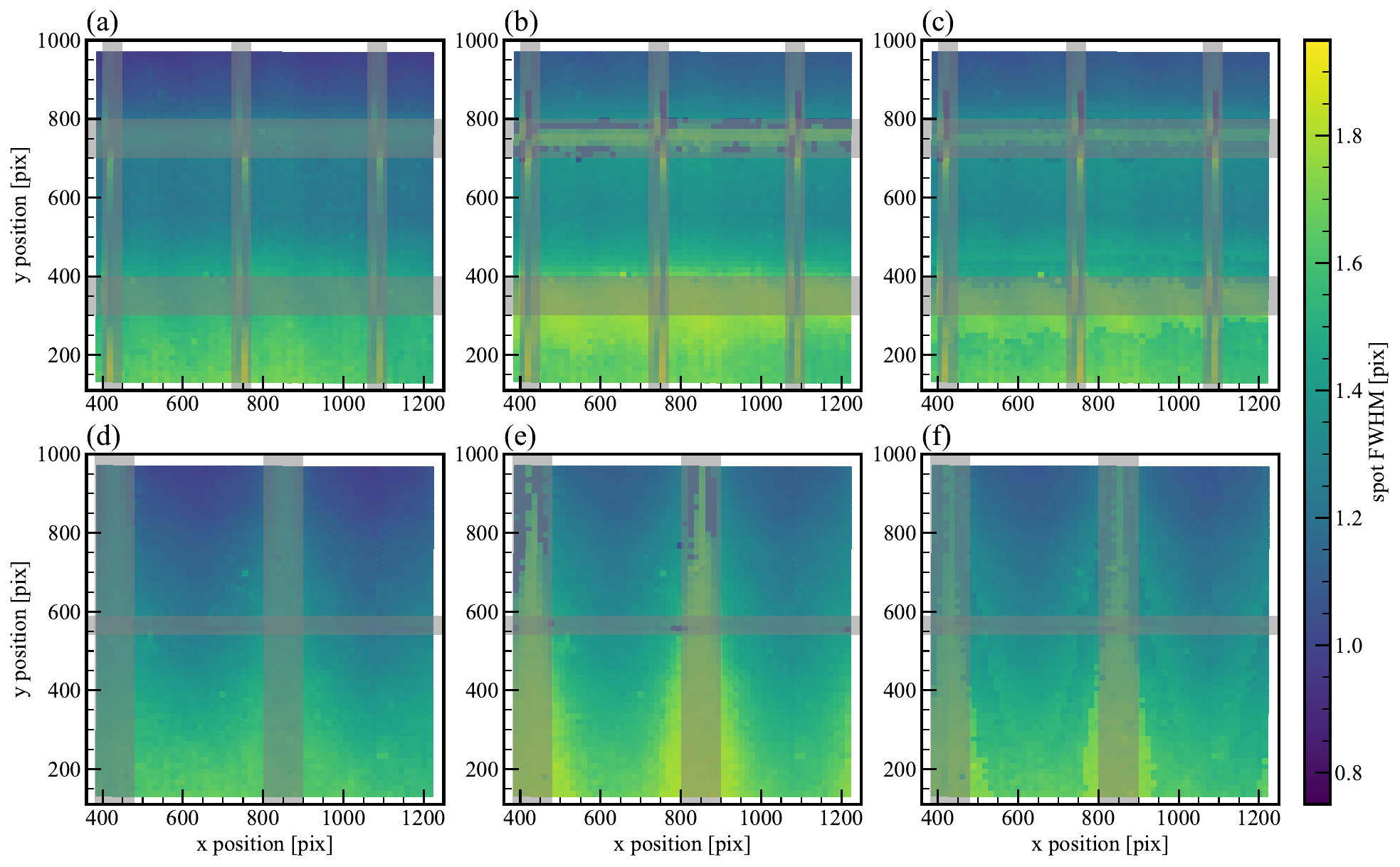}
  \caption{Measured spot FWHM map with the three different models. The gray-shaded regions correspond to the locations of the MLA stitch lines and where the spot centroid falls between pixels, making them highly susceptible to undersampling effects. (a) Spot FWHM in x-direction fitted with two-dimensional Gaussian. (b) Spot FWHM in x-direction fitted with rectangular PSF. (c) Spot FWHM in x-direction fitted with combination of the two models. (d) Spot FWHM in y-direction fitted with two-dimensional Gaussian. (e) Spot FWHM in y-direction fitted with rectangular PSF. (f) Spot FWHM in y-direction fitted with combination of the two models.
  }
  \label{fig:fwhmmap}
\end{figure}

After fitting with the models, the FWHM values were derived from the analytical formalism of the FWHM of the model functions. 
\autoref{fig:fwhmmap} shows maps of the FWHM in the x and y directions obtained for each spot. 
The gray-shaded regions correspond to the locations of the MLA stitch lines and where the spot centroid falls between pixels, making the fitting highly susceptible to undersampling effects.
The overall distribution of the FWHM exhibits a trend consistent with the image shown in \autoref{fig:spotimage}, where the spot size is smaller at the top of the image and increases toward the bottom. This trend indicates a tilt between the MLA and the detector plane. To estimate the tilt quantitatively, the median of the y-direction FWHM in each row of the lower panels of \autoref{fig:fwhmmap} was plotted as a function of the y position for each of the three models, which showed an approximately linear trend. The measured FWHM was then compared with a through-focus model of the spot. In this model, the optical PSF of a lenslet was computed with the physical optics propagation tool of Zemax OpticStudio, convolved with a Gaussian function so that its FWHM matches that measured for the individual MLA, binned into the 9\,$\mu$m pixels of the detector, and fitted in the same way as the measured spots. The Gaussian convolution was introduced because the actual spots are broader than the ideal PSF of a lenslet, owing to effects not included in the optical model. Since the spot of a single lenslet could not be measured directly on the detector, the FWHM measured in the test of the individual MLA, which also includes the aberrations of the relay lenses, was used as the best available reference. For all three models, this comparison showed that the MLA-detector separation at the bottom of the central $60 \times 60$ spots is about 60\,$\mu$m smaller than that at the top, consistent with the trend in the pixel scale described in \S\ref{sec:pixscale}. Over the 7.56\,mm height of this region, this difference corresponds to a tilt of about 0.45 degree.

\begin{figure}
  \centering
  \includegraphics[width=0.65\linewidth]{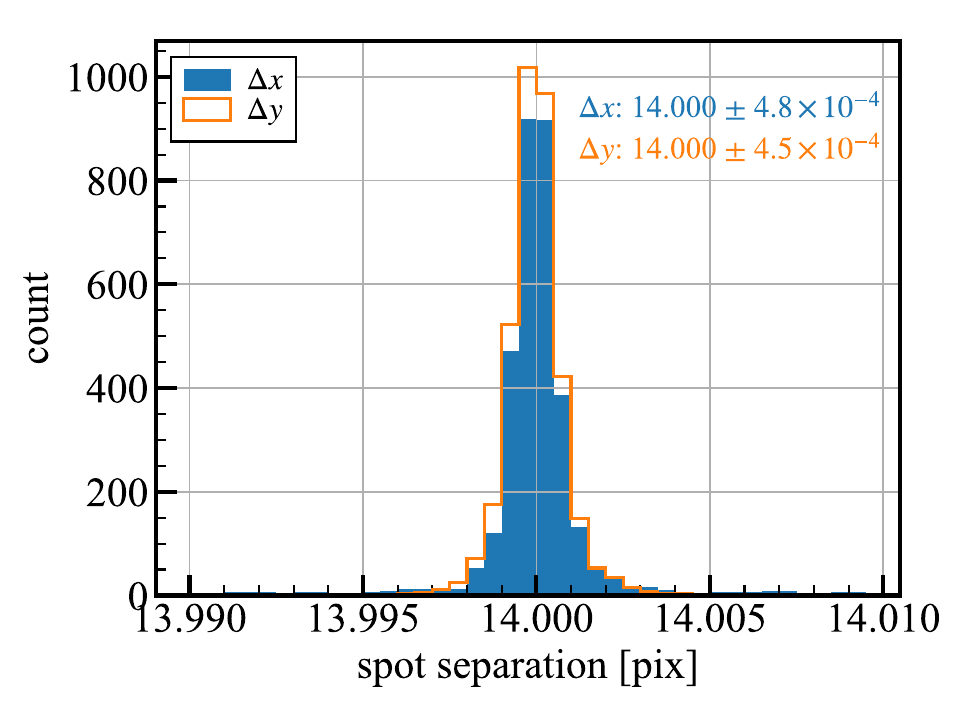}
  \caption{Histogram of the spot centroid intervals. The blue and orange histograms represent the intervals in the $x$ and $y$ directions, respectively. The values in the upper right of the figure indicate the mean and standard deviation for each histogram.}
  \label{fig:spotseparation}
\end{figure}

The spot separation was determined by calculating the spatial separation between the adjacent spots on the obtained spot image. This method allows us to investigate a distribution of the spot separation by utilizing all available spots. The results, shown in \autoref{fig:spotseparation}, yield an average separation of 14.0 pixels as designed, corresponding to a lenslet pitch of 126\,$\mu$m. By eliminating the relay optics, the spot grid alignment is determined solely by the manufacturing precision of the MLA, remaining unaffected by aberrations typically introduced by relay systems.

While the spot separation aligns with the design, the spatial non-uniformity in spot quality characterized by the FWHM gradient observed in \autoref{fig:fwhmmap} indicates that the MLA parallelism relative to the detector surface is the dominant factor limiting performance. This necessitates a more detailed investigation into the pixel scale and its field dependence, as discussed in the following section.

\subsection{Pixel Scale Measurement}
\label{sec:pixscale}

\begin{figure}
  \centering
  \includegraphics[width=0.7\linewidth]{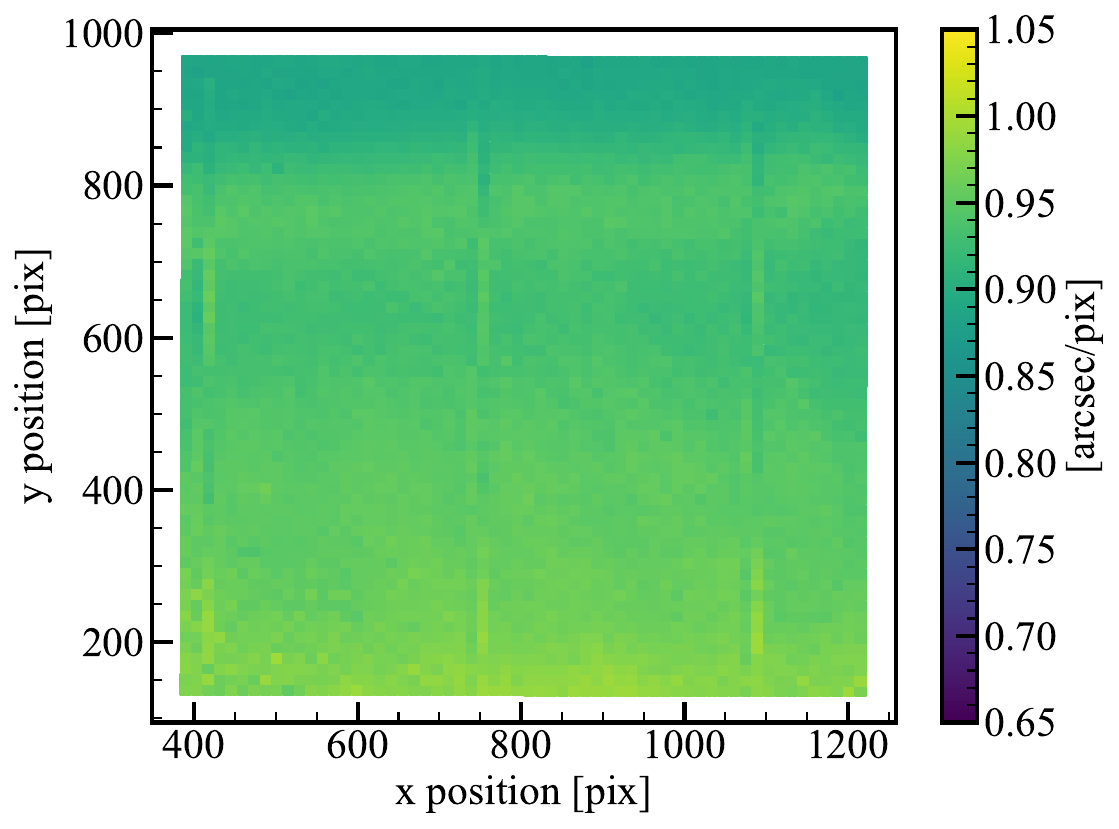}
  \caption{Spatial distribution of the pixel scale in units of arcsec/pixel measured for the central $60 \times 60$ spots on the detector, which is the same region as shown in \autoref{fig:spotimage}. 
  }
  \label{fig:pixscalemap}
\end{figure}

To determine the pixel scale, defined as the on-sky angle corresponding to one detector pixel, we acquired spot image data using the SH-WFS detector while translating the fiber light source from $-3\ \mathrm{mm}$ to $+3\ \mathrm{mm}$ in $1\ \mathrm{mm}$ increments. Based on these data, the displacement of each spot relative to the fiber movement was converted into the SH-WFS pixel scale. The resulting map for the central $60 \times 60$ spots is shown in \autoref{fig:pixscalemap}. The pixel scale ranges from 0.861 arcsec/pixel in the upper region of the detector, which is within 0.5\% of the design value of 0.857 arcsec/pixel, to 0.993 arcsec/pixel in the lower region, with a mean of 0.937 arcsec/pixel. The pixel scale thus shows a distinct spatial trend, increasing toward the lower part of the field. Combined with the FWHM analysis, this trend indicates that the MLA is tilted such that the microlenses in the lower region are closer to the detector than the design focal length. This proximity causes slight defocusing, which reduces the projected displacement of the spots and consequently results in a larger effective pixel scale.

Since the requirement applies to the mean pixel scale, the mean of 0.937 arcsec/pixel, which exceeds the upper limit of 0.86 arcsec/pixel by about 9\%, indicates that the requirement is not met with the current alignment. This tilt was not detected during the alignment described in \S\ref{sec:alignment}, because the alignment relied on visual inspection under the microscope, and the optical tests were performed only after the assembly was fixed and purged with dry nitrogen. Since the detector can be operated without cooling before the assembly is fixed and purged, the alignment and the optical verification can be iterated in future assemblies by illuminating the MLA with a collimated beam, for example through the 4-F system, and monitoring the spot size and the pixel scale on the detector. This allows the tilt to be identified before the assembly is fixed.

\subsection{Field of View Measurement}
\label{sec:fov}

\begin{figure}
  \centering
  \includegraphics[width=\linewidth]{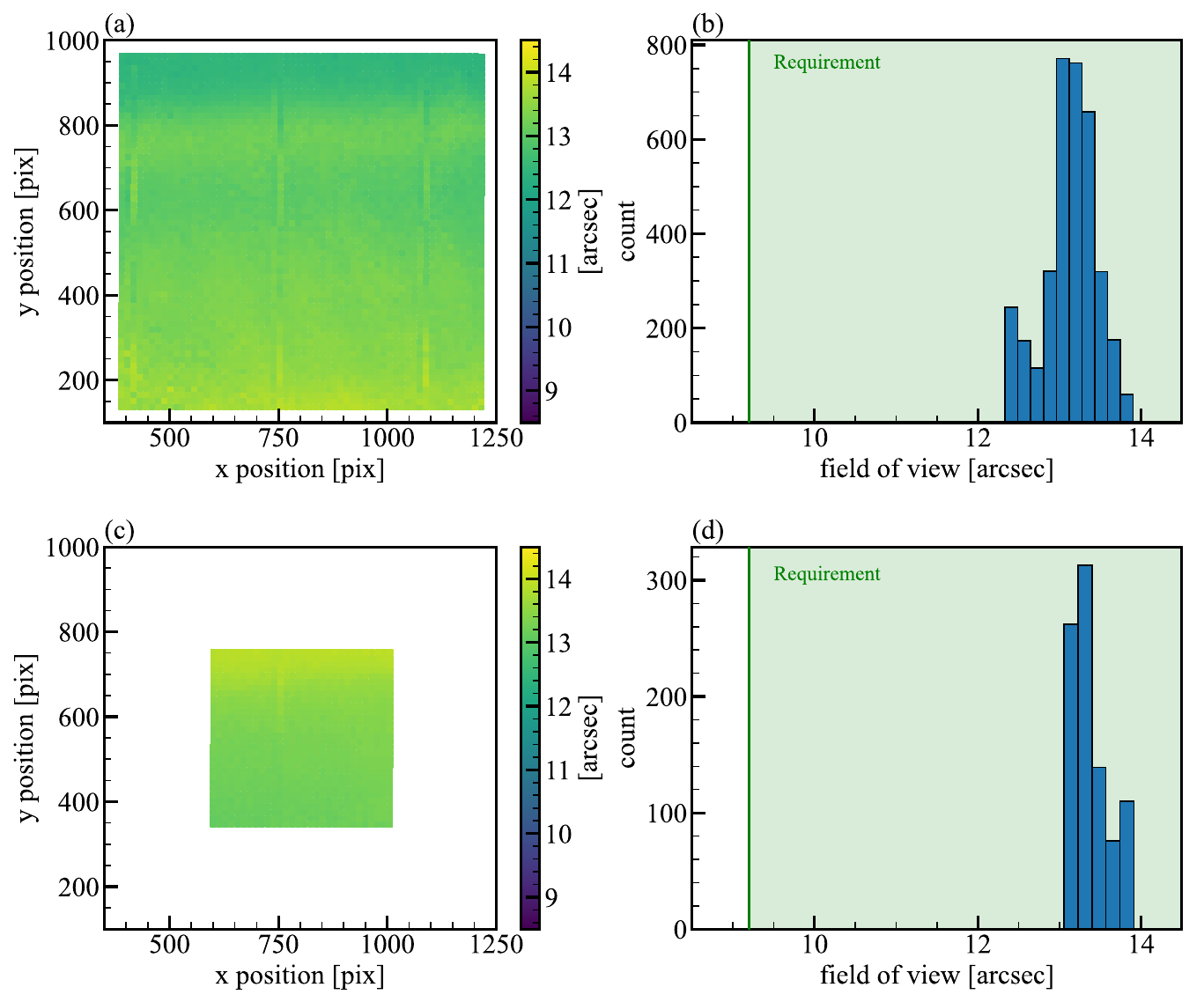}
  \caption{Results of the FoV measurements. (a) Spatial distribution of the FoV calculated by multiplying the measured pixel scale of each of the central $60 \times 60$ spots by the number of pixels per subaperture, which is 14. (b) Histogram of the FoV for all $60 \times 60$ spots. (c) Spatial distribution of the FoV measured for the central $30 \times 30$ spots by shifting each spot to the edge of its respective subaperture. (d) Histogram of the FoV for the $30 \times 30$ spots. The green shaded regions in the histograms indicate the FoV values that satisfy the requirement of 9.2 arcsec or larger.
  }
  \label{fig:FoVmap}
\end{figure}

Using the pixel scale results obtained in the previous section and considering that each subaperture consists of 14 pixels, we estimated the FoV map by simply multiplying the pixel scale map by 14. The resulting FoV map and its histogram are shown in panels (a) and (b) in \autoref{fig:FoVmap}. 

Separately, panels (c) and (d) in \autoref{fig:FoVmap} show a FoV map and its histogram derived from another dataset in which the fiber source was moved over a wider range of ±6 mm, twice the amplitude used for the pixel scale measurement. In this case, because the large fiber displacement caused the beam to be partially vignetted at the pupil plane of the 4-F optical system, valid results were obtained only for the central $30\times30$ spots. The two FoV maps show broadly consistent trends and show that the required FoV of more than 9.2 arcsec is achieved by all the spots. 

\subsection{Thermal Stability of Spot Position}
\label{sec:thermal}

We conducted a test to examine the positional stability of the spot positions with respect to the detector, in relation to the ``Lenslet Array Position'' requirement. As described in \S\ref{sec:mechparts} and \S\ref{sec:alignment}, the MLA is fixed to the MLA/window holder using adhesive, and the MLA/window holder is mounted on the camera body using three screws. In addition, adhesive is applied between the MLA/window holder and the custom front ring to seal the inside (\S\ref{sec:sealing}), which also serves as an additional fixation of the MLA. Therefore, mechanical causes for any misalignment between the MLA and the detector are considered unlikely. The most plausible cause of the positional alignment instability is the difference in thermal expansion or contraction between the detector and the camera housing when the temperature changes.

The spot positions were measured while the sensor temperature was varied between $-12\,^\circ$C and $+17\,^\circ$C using its cooling system. A collimated 589 nm laser beam was introduced to the MLA-detector assembly, following the setup described in \S\ref{sec:testsetup}. It is important to note that the sensor temperature is maintained at a constant operational setpoint by the camera control functionality during nominal operation. The regular operating conditions of the GMT specify an ambient air temperature range from $-3\,^\circ$C to $+19.5\,^\circ$C, and the coolant for the LTWS detectors is required to be delivered at $2.5 \pm 0.5\,^\circ$C below the ambient temperature. Since the C-BLUE 2 can cool the sensor down to approximately $45\,^\circ$C below the coolant temperature, the sensor can be kept at approximately $-27\,^\circ$C even at the highest ambient temperature, which provides sufficient margin for the operational setpoint below $-10\,^\circ$C. Therefore, the sensor temperature setpoint does not need to be changed within the regular operating conditions, and the temperature range from $-12\,^\circ$C to $+17\,^\circ$C applied in this test is much wider than that expected during operation. Note that this test varied the sensor temperature rather than the ambient temperature, and therefore does not fully reproduce the effect of ambient temperature changes at the observatory, which mainly affect the MLA/window holder and the camera housing. Testing the entire camera and MLA assembly in an environmental chamber would best reproduce such conditions, and this is left for future work.

\begin{figure}
  \centering
  \includegraphics[width=0.65\linewidth]{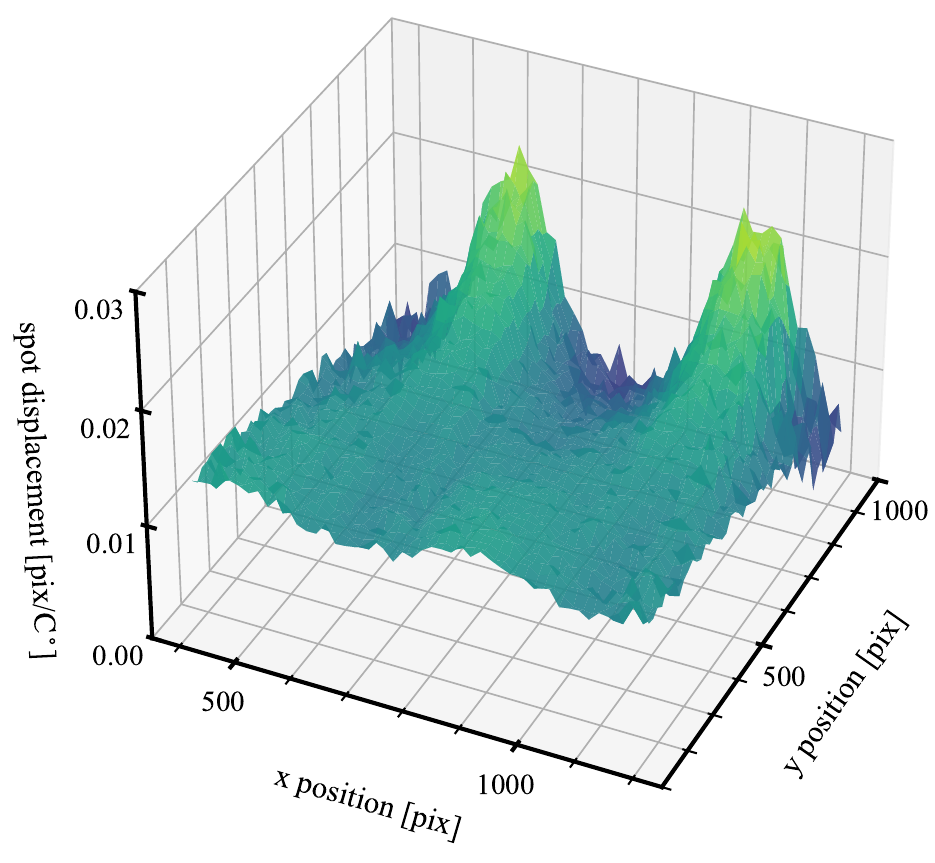}
  \caption{3D map of the spot displacement per 1\,$^\circ$C change in the sensor temperature. The displacement of each spot between the sensor temperatures of $-12\,^\circ$C and $+17\,^\circ$C was divided by the temperature difference of 29\,$^\circ$C.}
  \label{fig:tempstability}
\end{figure}

Change in MLA spot positions is shown in \autoref{fig:tempstability}. At each spot position determined by $(x,y)$, the height corresponds to the displacement amount for a 1 °C temperature change. From the results, there are two strong peaks in spot displacement around $x = $ 620 and 1050 pixel, at $y = $ 900 pixel. Since this map was calculated from the two measurements at the extreme sensor temperatures, it represents the average displacement per degree over the temperature range, and the linearity of the response with respect to temperature was not evaluated in this test. The localized peaks suggest that they result from thermal expansion or contraction of the MLA mounting structure. The positions of these peaks do not correspond to the bonding points shown in panel (b) of \autoref{fig:actualParts2}. Since the MLA is rectangular, the difference in thermal contraction between the MLA and the MLA/window holder is larger along its long side than along its short side. This non-uniform pattern might therefore be caused by the force applied to the MLA particularly along its long side. Nevertheless, the effect per degree of temperature change is only 0.02 pixels. Assuming a 5 °C variation in sensor temperature during operation for instance, the maximum displacement would be 0.1 pixels. This is smaller than the requirement of 0.25 pixels, and thus it can be concluded that the requirement is satisfied.

\FloatBarrier
\subsection{Summary of Verification}
\label{sec:summary}

The key requirements of the SH-WFS listed in \autoref{tab:requirements} are summarized in \autoref{tab:summary}, together with the corresponding results obtained in this study.

\begin{table}
\caption{Summary of the key requirements listed in \autoref{tab:requirements} and the corresponding results obtained in this study.}
\label{tab:summary}
\begin{center}
\begin{tabular}{p{3.6cm}p{3.9cm}p{5.0cm}l}
\hline
Item & Requirement & Result & Section \\
\hline\hline
\raggedright WFS type and size (P1) & \raggedright 60 subapertures across the pupil diameter & \raggedright $60 \times 60$ spots with a mean separation of 14.0 pixels & \S\ref{sec:spotsize}\rule[-1ex]{0pt}{3.5ex} \tabularnewline
\raggedright Field of view (P2) & \raggedright $\geq$ 9.2 arcsec (goal: 12.0 arcsec) & \raggedright $\geq$ 9.2 arcsec for all spots & \S\ref{sec:fov}\rule[-1ex]{0pt}{3.5ex} \tabularnewline
\raggedright Pixel scale (P3) & \raggedright Mean of 0.70 to 0.86 arcsec/pixel & \raggedright 0.861 to 0.993 arcsec/pixel, mean 0.937 arcsec/pixel & \S\ref{sec:pixscale}\rule[-1ex]{0pt}{3.5ex} \tabularnewline
\raggedright Lenslet array position (P4) & \raggedright $\leq$ 25\% of a pixel & \raggedright 0.02 pixel/$^\circ$C at maximum for the sensor temperature change & \S\ref{sec:thermal}\rule[-1ex]{0pt}{3.5ex} \tabularnewline
\raggedright Image quality (P5) & \raggedright PSF FWHM $<$ 0.4 arcsec & \raggedright $0.341 \pm 0.035$ arcsec for the individual MLA & \S\ref{sec:spotsize}\rule[-1ex]{0pt}{3.5ex} \tabularnewline
\raggedright Detector number of pixels (P6) & \raggedright $\geq 720 \times 720$ (goal: $840 \times 840$) & \raggedright $1608 \times 1104$ & \S\ref{sec:detector}\rule[-1ex]{0pt}{3.5ex} \tabularnewline
\raggedright Detector frame rate (P7) & \raggedright $\geq$ 500 frames/s & \raggedright 604 frames/s (12 bits, 848 rows) & \S\ref{sec:detector}\rule[-1ex]{0pt}{3.5ex} \tabularnewline
\raggedright Detector read noise (P8) & \raggedright $\leq$ 3.0 $e^{-}$/pixel & \raggedright 2.33 $e^{-}$/pixel & \S\ref{sec:detector}\rule[-1ex]{0pt}{3.5ex} \tabularnewline
\raggedright Inoperable pixels (P9) & \raggedright $<$ 0.1\% & \raggedright $\leq$ 0.02\% & \S\ref{sec:detcosmetics}\rule[-1ex]{0pt}{3.5ex} \tabularnewline
\raggedright Inoperable pixel clusters (P10) & \raggedright $<$ 1\% of subapertures$^{a}$ & \raggedright $\leq$ 0.6\% & \S\ref{sec:detcosmetics}\rule[-1ex]{0pt}{3.5ex} \tabularnewline
\hline
\end{tabular}\\[1ex]
\parbox{14.5cm}{\footnotesize $^{a}$Criterion based on the rationale of the requirement in \autoref{tab:requirements}, as described in \S\ref{sec:detcosmetics}.}
\end{center}
\end{table}

\section{Conclusions}

In this study, we have proposed, designed, and experimentally validated a relay-optics-free SH-WFS for the GMT-LTAO LTWS. By positioning a custom-designed MLA directly in front of the C-BLUE 2 camera with its protective window removed, we achieved a significantly simplified and compact optical configuration. This design approach not only reduces the system's physical size but also minimizes optical losses and eliminates potential aberrations typically introduced by conventional relay optics. Our prototyping results demonstrate the technical feasibility of this configuration. Key achievements include:
\begin{enumerate}
\item Detector-MLA Integration: We developed a custom mechanical interface and a high-precision alignment methodology to address the challenges posed by the extremely short backfocal length of 0.105 mm of the MLA. The lateral and rotational alignment was achieved, whereas a residual tilt between the MLA and the detector remains to be reduced.
\item Performance Verification: Optical testing confirmed that the spot separation of 14.0 pixels matches the design. The FWHM and pixel scale distributions revealed a tilt between the MLA and the detector plane, which causes the pixel scale to deviate from the design value. Reducing this tilt is therefore necessary to fully satisfy the requirements, and the alignment procedure will be revised so that the alignment and the optical verification with the uncooled detector can be iterated before the assembly is fixed.
\item Environmental Stability: We established a robust sealing and dry-nitrogen purging process, enabling stable detector operation at temperatures below $-10^{\circ}\mathrm{C}$ without condensation, which is critical for minimizing dark current.
\end{enumerate}
The experimental results indicate that while the elimination of relay optics makes the system performance highly dependent on the MLA manufacturing precision and its alignment parallelism, it offers a stable and cost-effective alternative for next-generation large telescopes requiring numerous SH-WFS units. Future work will focus on further refining the alignment precision to eliminate the observed FWHM spatial gradient and utilizing larger-format masks to mitigate stitching errors in the MLA fabrication. This prototyping phase marks a significant step toward the final implementation of the GMT-LTAO system, providing a verified baseline for its high-order wavefront sensors.

\subsection* {Disclosures}
The authors declare that there are no financial interests, commercial affiliations, or other potential conflicts of interest that could have influenced the objectivity of this research or the writing of this paper. Claude (Opus 5.5, Anthropic) was used to improve the language, grammar, and readability of the manuscript. All AI-assisted text was reviewed and edited by the authors, who take full responsibility for the content of the manuscript.

\subsection* {Code and Data Availability}
Code and data can be made available upon reasonable request to the corresponding authors.

\subsection* {Acknowledgements}
The Giant Magellan Telescope is being developed by the GMTO Corporation, a 501(c)(3) nonprofit, and an international consortium of 16 universities and research institutions from the United States, Australia, Brazil, Israel, South Korea, and Taiwan, in partnership with our host country, Chile. GMTO is a partner in the U.S. Extremely Large Telescope Program (US-ELTP).    
This work was funded by GMT under the National Science Foundation sponsored Cooperative Agreement Award No. 2332336.
Zibo Ke provided the experimental angular transmission data for the Sony IMX425LLJ \cite{Zibo2022}.


\bibliography{GMT_LTAO_MLA}   
\bibliographystyle{spiejour}   


\end{spacing}
\end{document}